\documentclass[twocolumn]{aastex701}
\usepackage{amsmath}	
\usepackage{amssymb}	

\usepackage{CJKutf8}

\newcommand{\vect}[1]{\boldsymbol{#1}}
\newcommand{\matr}[1]{\mathbf{#1}}

\newcommand{\renc}{r_{\text{enc}}} 
\newcommand{\rvol}{r_{\text{vol}}} 
\newcommand{\rpja}{r_{\text{pja}}} 

\newcommand{\xenc}{x_{\text{enc}}}
\newcommand{\xvol}{x_{\text{vol}}}

\newcommand{\rmin}{r_{\text{min}}}
\newcommand{\rmax}{r_{\text{max}}}

\newcommand{\xmin}{x_{\text{min}}}
\newcommand{\xmax}{x_{\text{max}}}

\newcommand{\Cext}{C_{\text{ext}}}
\newcommand{\Cabs}{C_{\text{abs}}}
\newcommand{\Csca}{C_{\text{sca}}}

\begin{document}

\title{Constraining dust composition through resolved polarized, scattering phase functions of debris disks using irregularly shaped grains: a \texttt{glitterin} application of HR 4796A}

\author[orcid=0000-0001-7233-4171]{Zhe-Yu Daniel Lin (\begin{CJK*}{UTF8}{bkai}林哲宇\end{CJK*})}
\altaffiliation{Jansky Fellow of the National Radio Astronomy Observatory}
\affiliation{National Radio Astronomy Observatory, 520 Edgemont Road, Charlottesville, VA 22903, USA}
\affiliation{Earth and Planets Laboratory, Carnegie Science, 5241 Broad Branch Rd NW, Washington, DC 20015, USA}
\email[show]{dlin@nrao.edu}

\author[orcid=0000-0001-6654-7859]{Alycia J. Weinberger}
\affiliation{Earth and Planets Laboratory, Carnegie Science, 5241 Broad Branch Rd NW, Washington, DC 20015, USA}
\email{aweinberger@carnegiescience.edu}

\author[0000-0001-8531-038X]{Jay K. Kueny}
\affiliation{Steward Observatory, University of Arizona, Tucson, 933 N Cherry Ave, Tucson, AZ 85721, USA}
\affiliation{James C. Wyant College of Optical Sciences, University of Arizona, 1630 E. University Blvd., Tucson, AZ 85721, USA}
\affiliation{National Science Foundation Graduate Research Fellow}
\email{jkueny@arizona.edu}

\author[orcid=0000-0002-4177-7364]{Gorden Videen}
\affiliation{Space Science Institute, 4750 Walnut Street, Boulder Suite 205, CO 80301, USA}
\affiliation{Kyung Hee University, Yongin, South Korea}
\affiliation{Department of Atmospheric Sciences, Texas A\&M University, College Station, TX, USA}
\email{gorden.videen@gmail.com}

\begin{abstract}

The dust scattering phase function and its polarization of the debris disk around HR~4796A have been difficult to explain using spherical grains. We utilize \texttt{glitterin}, which is a neural network trained on scattering of irregularly shaped grains and systematically analyze the effects of the complex refractive index ($n+ik$) and size distribution. We model the phase functions $Z_{11}^{*}$ at $i'$-band ($\lambda$=762~nm) and $z'$-band ($\lambda$=909~nm) observed with the Magellan extreme adaptive optics instrument (MagAO-X). We also incorporate the phase function at $K_{1}$-band ($2.05$~$\mu$m) and its linear polarization fraction $N_{12}$ observed with the Gemini Planet Imager (GPI).
We find that material with $k\sim 3$ can simultaneously explain the peculiar shape of $Z_{11}^{*}$ and the large, 50\%, forwardly peaked $N_{12}$. 
The results favor iron with a comparable $k$ at $\lambda=1$~$\mu$m and we assess that radiation pressure is unable to remove the small iron particles due to its larger specific weight. We find that iron is capable of reproducing the red slope seen in scattered light. However, iron is inefficient in emission and requires a separate dust population to simultaneously explain the scattered light and emission at millimeter wavelengths. 
The frequently observed ``universal phase function" of dust scattering likely originates from the abundance of small grains and material of small $k$, like water ice and silicates, in debris disks around late-type stars or other astrophysical environments. 

\end{abstract}


\section{Introduction} \label{sec:introduction}

Debris disks are extrasolar analogues of the Solar System’s asteroid and Kuiper belts. The dust is optically thin and is largely generated by collisional grinding of larger planetesimals, radiation pressure, and Poynting–Robertson drag \citep[e.g.][]{Backman1993prpl.conf.1253B, Wyatt2008ARA&A..46..339W, Hughes2018ARA&A..56..541H}. 
High angular-resolution observations of debris disks provide incredible detail from the optical \citep[e.g.][]{Smith1984Sci...226.1421S, Krist2010AJ....140.1051K, Soummer2014ApJ...786L..23S, Chen2020ApJ...898...55C},
infrared \citep[e.g.][]{Gaspar2023NatAs...7..790G, Su2024ApJ...977..277S}, 
to millimeter wavelengths \citep[e.g.][]{MacGregor2017ApJ...842....8M, Chittidi2025ApJ...990L..40C, Marino2026A&A...705A.195M, Milli2026A&A...705A.199M},  
in addition to polarization \citep[e.g.][]{Tamura2006ApJ...641.1172T, Milli2019A&A...626A..54M, Esposito2020AJ....160...24E, Hull2022ApJ...930...49H, Olofsson2024A&A...688A..42O, Hom2025AJ....170...46H}.

In the optical to near-IR, light from the star is scattered to the observer and the azimuthal profile of the scattered light is a direct result of the scattering phase function of the dust. Resolved images of inclined debris disks can be used to sample the phase function over a broad range of scattering angles $\theta$ in a single observation.
Several studies have shown that the scattering phase function of debris disks have a strong forward-scattering peak, a shallow, decreasing slope at intermediate scattering angles, and a backscattering peak when $\theta \gtrsim 150^{\circ}$ \citep[e.g.][]{Hughes2018ARA&A..56..541H}. Intriguingly, the shape for various cases appear similar and also resembles those of the Zodiacal light \citep[e.g.][]{Leinert1976A&A....47..221L, Hong1985A&A...146...67H} and the rings of Saturn \citep{Hedman2015ApJ...811...67H}, suggesting a nearly universal phase function. 

The debris disk around HR~4796A shows a notable exception to the universal phase function \citep{Duchene2020AJ....159..251D, Hom2024MNRAS.528.6959H}. The system is located at a distance of 72.248~pc \citep{Gaia2023A&A...674A...1G} with an A0 star and the dust is confined to a narrow ring at $\sim 77$~au. The ring is fairly inclined to the observer at inclination $i \sim 76.5^{\circ}$ covering $\theta \sim 13.5^{\circ}$ to $166.5^{\circ}$ \citep[e.g.][]{Koerner1998ApJ...503L..83K, Jayawardhana1998ApJ...503L..79J, Schneider1999ApJ...513L.127S, Schneider2009AJ....137...53S, Milli2017A&A...599A.108M}. Numerous observations show qualitatively similar scattering phase functions with a forward-scattering peak within $\theta \lesssim 50^{\circ}$ and a moderate rise towards backscattering when $\theta \gtrsim 50^{\circ}$ \citep{Milli2017A&A...599A.108M, Chen2020ApJ...898...55C, Arriaga2020AJ....160...79A, Kueny2026ApJ..1001..189K}. 
The polarization fraction at $K_{1}$-band ($\lambda=2.05$~$\mu$m) using GPI has a maximum of $\sim 50\%$ peaking at $\theta \sim 40^{\circ}$ \citep{Perrin2015ApJ...799..182P, Arriaga2020AJ....160...79A}. Recently, \cite{Bonduelle2026A&A...714A.497B} observed additional scattering phase functions and polarization fraction from $\lambda$=0.63~$\mu$m to 1.25~$\mu$m using SPHERE/IRDIS and SPHERE/ZIMPOL which show similar scattering phase functions and forwardly peaked polarization fraction. 

Efforts to model debris-disk phase functions often rely on the analytical Henyey--Greenstein (HG) function whose level of forward scattering can be controlled by an asymmetry parameter \citep{Henyey1941ApJ....93...70H}. A single HG function often cannot properly characterize the empirical phase function and multiple HG functions are required \citep[e.g.][]{MillarBlanchaer2015ApJ...811...18M, Hedman2015ApJ...811...67H}. While serving as a useful empirical characterization, the main downside is its lack of connection to physical properties of the grains regardless of the number of HG components. 
The intense forward-scattering peak is a natural result from scattering of grains that are much larger than the wavelength of light, whereas grains much smaller than the wavelength of light scatter symmetrically in the forward and backscattering directions \citep[e.g.][]{Tazaki2016ApJ...823...70T}. In addition to the grain size, the scattering phase function depends on other grain properties like their shape and composition \citep[e.g.][]{Zubko2009JQSRT.110.1741Z}. 

Connecting the grain properties to observations is not simple. 
Grain models based on Lorenz-Mie theory for homogeneous spheres have been applied to debris disks with limited success, especially when applied to HR~4796A \citep[e.g.][]{Arriaga2020AJ....160...79A, Olofsson2020A&A...640A..12O}.
It is well known that light scattering by spheres is a poor approximation of light scattering by randomly oriented, irregularly shaped grains both from laboratory experiments \citep[e.g.][]{Munoz2006A&A...446..525M, Munoz2025JQSRT.33109252M, Martikainen2025MNRAS.537.1489M} and numerical simulations \citep[e.g.][]{Shen2008ApJ...689..260S, Zubko2024JQSRT.32309053Z}. 
Indeed, past modeling efforts of HR~4796A using spheres cannot explain both the total intensity and the polarization fraction simultaneously \citep{Arriaga2020AJ....160...79A}. 
However, applying numerical simulations (e.g., through the Discrete Dipole Approximation) is too computationally costly to be practical \citep[e.g.][]{Arnold2019AJ....157..157A, Arnold2022ApJ...930..123A, Lodge2024MNRAS.535.1964L}. As an attempt to alleviate the computational barrier, \cite{Lin2025PASP..137l4502L} released \texttt{glitterin}, a neural network trained on scattering simulations of irregularly shaped grains using ADDA \citep{Yurkin2011}, offering a fast alternative to Lorenz-Mie theory. 
Using \texttt{glitterin}, \cite{Kueny2026ApJ..1001..189K} suggested that dust with relatively high refractive index could explain HR~4796A although a detailed fitting remained unexplored. 

In this paper, we explore how the composition of irregularly shaped grains connects to the observed scattering phase function and polarization fraction. Sec.~\ref{sec:methods} inspects the impacts of composition and demonstrates that the phase function probes different sizes at different scattering angles. Sec.~\ref{sec:application} analyzes the phase functions of HR~4796A and suggests that the unique scattering phase function and degree of linear polarization require a depletion of small grains and require grains of relatively high refractive index compared to the typical silicates. 
We discuss the implications in Sec.~\ref{sec:discussion} and summarize in Sec.~\ref{sec:conclusion}.

\section{Phase function as a probe of grain composition and size} \label{sec:methods}

This section establishes the basic theoretical tools for understanding the scattering phase functions and polarization fraction from a debris disk. Sec.~\ref{sec:problem_setup} formalizes the radiation transfer problem and its notation for the rest of the paper. Sec.~\ref{sec:dust_model} explains the dust models used in this work. Sec.~\ref{sec:effects_of_composition}, Sec.~\ref{sec:effects_of_size_distribution}, Sec.~\ref{sec:removing_smallest_grains}, and Sec.~\ref{sec:effects_of_inclination} gradually build the physical intuition by inspecting the effects of composition, size distribution, removal of smallest grains, and disk inclination on the phase functions. Sec.~\ref{sec:flux_density_model} formalizes a flux density model for scattered light and thermal emission of a disk that will be used in Sec.~\ref{sec:application}.

\subsection{Problem Setup} \label{sec:problem_setup}
The polarized radiation-transfer equation at a given frequency $\nu$ is
\begin{align} \label{eq:radiation_transfer}
    \frac{d \vect{S}_{\nu} }{ds}
    = - N_{d} \Cext \vect{S}_{\nu}
    + N_{d} \Cabs \vect{B}_{\nu}
    + N_{d} \oint \matr{Z}(\Omega') \vect{S}_{\text{inc}}
    d \Omega'
\end{align}
where $\vect{S}_{\nu}=(I_{\nu},Q_{\nu},U_{\nu},V_{\nu})^{T}$ is the Stokes parameter, $\vect{S}_{\text{inc}}$ is the Stokes parameters of the incoming radiation (also frequency dependent), $s$ is the pathlength along the line of sight, and $N_{d}$ is the number density of the dust in counts per unit volume. $\vect{B}_{\nu}=(B_{\nu}(T),0,0,0)^{T}$ represents the unpolarized, blackbody thermal emission of the dust with a given temperature $T$. Eq.~\ref{eq:radiation_transfer} assumes that grains are randomly oriented and not systematically aligned as a population. $\Cext$ and $\Cabs$ are the extinction and absorption cross-sections, respectively. 
$\matr{Z}$ is the $4 \times 4$ scattering matrix that depends on the angle between the incoming and outgoing radiation \citep[e.g.][]{vandeHulst1957lssp.book.....V}. The cross-sections are generally frequency dependent, but not explicitly denoted. 
The last term integrates over all steradians $\Omega'$ of the incoming radiation and scatters to the line of sight. The scattering cross-section $\Csca$ is related to $\Cext$ and $\Cabs$ through 
\begin{align}
    \Cext = \Cabs + \Csca
\end{align}
from conservation of energy. 

For debris disks in the optical/near-IR wavelengths, we assume the source of the incoming radiation is from the star and is unpolarized. We can also ignore dust thermal emission in these wavelengths. Since debris disks are optically thin, we ignore dust extinction and only consider single scattering (ignoring multiple scattering).
We further assume the disk is geometrically thin by ignoring any variations in the line of sight and the emergent $I_{\nu}$ and $Q_{\nu}$ simplify to
\begin{align} \label{eq:emergent_IQ}
    \begin{pmatrix}
        I_{\nu} \\
        Q_{\nu}
    \end{pmatrix}
    &= N_{d} \Delta s I_{\text{inc}}
    \begin{pmatrix}
        Z_{11}(\theta) \\
        Z_{12}(\theta) \\
    \end{pmatrix}
\end{align}
where $\theta$ is the scattering angle between the direction of the incoming stellar radiation to the direction of the observer and $\Delta s$ is the pathlength. $Z_{11}$ and $Z_{12}$ are two elements of $\matr{Z}$ which completely determine the azimuthal profile of the total intensity and polarized light.

The scattered light observations often most reliably measure the relative profile of $Z_{11}$ and not the absolute values. Thus, for convenience, we consider the scattering phase function which is $Z_{11}$ normalized at $\theta=90^{\circ}$, denoted as $Z_{11}^{*}$:
\begin{align} \label{eq:Z11_p}
    Z_{11}^{*} &\equiv \frac{ Z_{11} }{ Z_{11}(\theta=90^{\circ}) }
\end{align}
which is a unitless quantity. 
Furthermore, we denote the polarization fraction as
\begin{align} \label{eq:N12}
    N_{12} &\equiv - \frac{Z_{12}}{Z_{11}}
\end{align}
which is positive when the polarization is perpendicular to the scattering plane. 
\footnote{This is not to be confused with the polarized scattering phase function which corresponds to linear polarized intensity and is proportional to $Z_{12}$ (Eq.~\ref{eq:emergent_IQ}) or denoted by $Z_{12}^{*}$ if normalized at some $\theta$ following our notation \citep[e.g.][]{Milli2019A&A...626A..54M,  Schmid2021A&A...655A..83S}.}
For the rest of this section, we first explore the effects of varying the refractive index $m$ at various given sizes, then we aim to understand the impacts of size distribution and how these both play an important role in interpretating the phase functions of debris disks. 

\subsection{Dust Model} \label{sec:dust_model}
The values of $\Cext$, $\Cabs$, and $\matr{Z}$ depend on the wavelength of light $\lambda$ and the properties of the dust grains, including their shape, size, and composition, which are deteremined by \texttt{glitterin}.
The shapes of grains in \texttt{glitterin} follows the procedure of Agglomerated Debris Particles \citep{Zubko2009JQSRT.110.1741Z}, which guarantees irregular structures. 

Characterizing the size of irregularly shaped particles is not straightforward as there are three different measures of size. 
The Agglomerated Debris Particles are parameterized by a circumscribing sphere of radius $\renc$. The radius of the sphere of equivalent volume is 
\begin{align} \label{eq:rvol_f_renc}
    \rvol^{3} \equiv f \renc^{3}
\end{align}
while the radius of the circle of equivalent projected-area is 
\begin{align} \label{eq:rpja_g_renc}
    \rpja \equiv g \renc^{2}
\end{align}
where $f=0.236$ and $g=0.611$ \citep{Zubko2024JQSRT.32309053Z}. 
We also define the corresponding size parameters 
\begin{align} \label{eq:size_parameter}
    x_{\iota} \equiv \frac{2 \pi r_{\iota}}{\lambda} 
\end{align}
where $\iota$ can be ``enc," ``vol," or ``pja" for $\renc$, $\rvol$, and $\rpja$, respectively.

Each grain is assumed to be homogeneous with a complex refractive index $m= n + i k$. 
The Discrete Dipole Approximation simulations use the filtered coupled dipole method implemented in ADDA \citep{Yurkin2007JQSRT.106..558Y, Yurkin2010PhRvE..82c6703Y, Yurkin2011}. We refer to \cite{Lin2025PASP..137l4502L} for the detailed setup of the training data and neural network architecture. In short, the maximum range of parameter space coverage is $\xenc \in [0.1, 65]$, $n \in [0.01, 4.5]$, and $k \in [10^{-4}, 4]$.

While utilizing \texttt{glitterin} is the main focus, we also use Lorenz-Mie theory due to technical challenges of assessing $\Cabs$ for very large $m$ in later sections. We use the \texttt{bhmie} code in the \texttt{dsharp\_opac} package \citep{Birnstiel2018ApJ...869L..45B}. 

\subsection{Effects of Composition} \label{sec:effects_of_composition}

\begin{figure*}
    \centering
    \includegraphics[width=\textwidth]{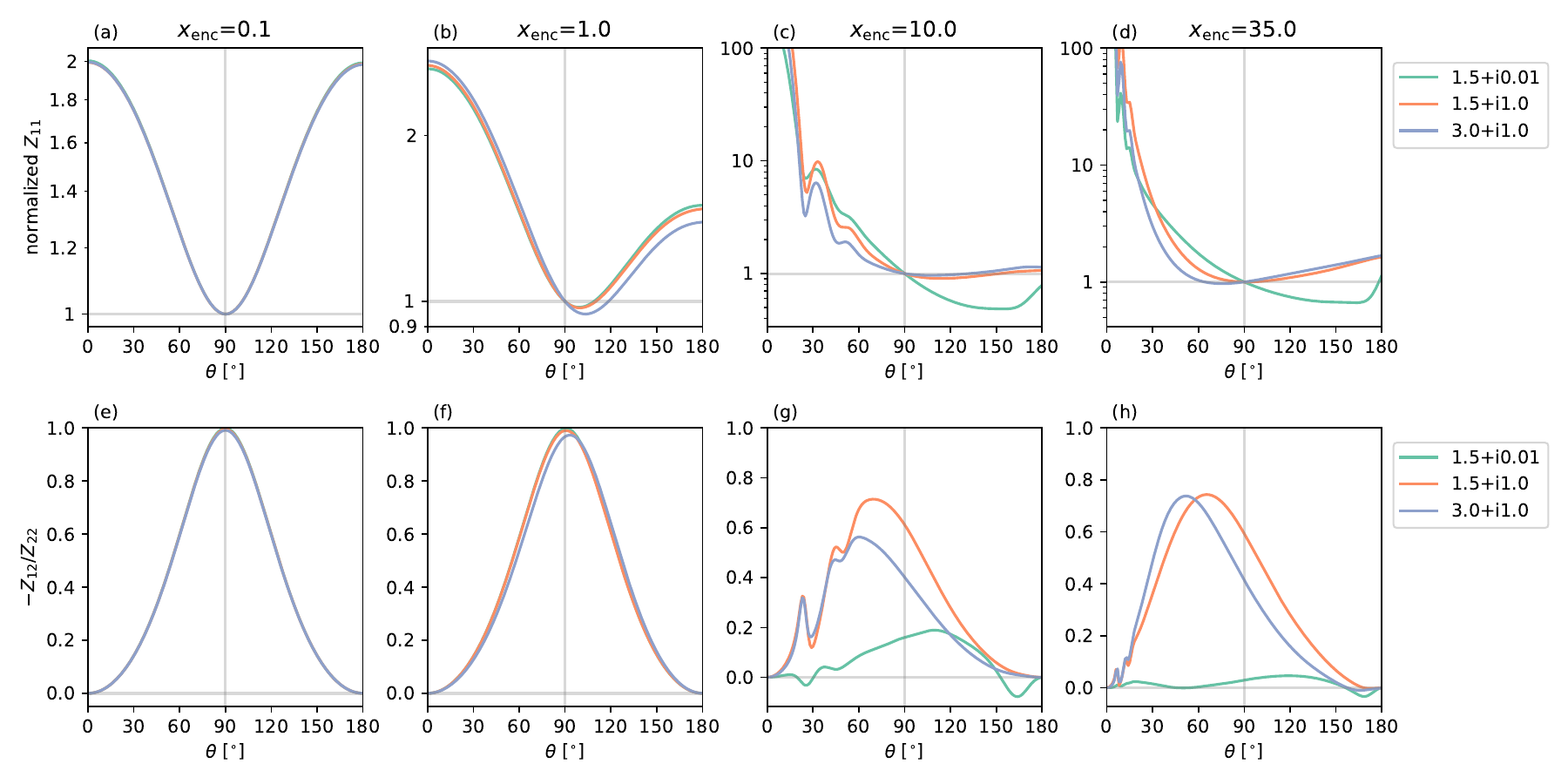}
    \caption{
        The angular dependence of the phase function and polarization fraction across sizes and refractive index. Top row: $Z_{11}$ normalized at $\theta=90^{\circ}$ (or simply $Z_{11}^{*}$ in the main text). Bottom row: the polarization $N_{12} \equiv - Z_{12} / Z_{11}$. Each column corresponds to different $\xenc$. Each panel compares the results for different refractive index $m$, including $1.5+0.01i$ (green), $1.5+i$ (orange), and $3+i$ (blue). 
        When $\xenc=0.1$ or $1$, neither $Z_{11}^{*}$ (panels a and b) nor $N_{12}$ (panels e and f) depend on the composition much. When $\xenc=10$, the $Z_{11}^{*}$ for $m=1.5+0.01i$ is clearly more forward scattering in the $30^{\circ}$ to $150^{\circ}$ range with a steep backscattering increase in $\theta>160^{\circ}$ (panel c). In contrast, $Z_{11}^{*}$ of the $m=1.5+i$ and $3+i$ cases in the $\theta>90^{\circ}$ region appears flatter. The $N_{12}$ is also clearly different, where the peaks of the more absorptive cases shift towards $\theta<90^{\circ}$, while the peak of $m=1.5+0.01i$ case shift towards $\theta>90^{\circ}$ (panel g). When $\xenc=35$, $Z_{11}^{*}$ of $m=1.5+0.01i$ maintains its forward-scattering profile, while the other two show a minimum at $\theta \sim 70^{\circ}$ with a slow, rising slope for $\theta>70^{\circ}$ (panel d). For $N_{12}$ with $\xenc=35$, the location of the peak for $m=1.5+0.01i$ remains in the backscattering half, like $\xenc=10$, while the peak magnitude is even more subdued. The peaks for $m=1.5+i$ and $3+i$ also remain in the forward-scattering half, while the magnitudes increase to $\sim 0.75$ (panel h).
    }
    \label{fig:Z11_N12_ang}
\end{figure*}

Fig.~\ref{fig:Z11_N12_ang} compares the scattering phase function $Z_{11}^{*}$ and polarization fraction $N_{12}$ for various compositions at given grain sizes. We consider $m=1.5+0.01i$, which is generally representative of silicates in the optical/NIR, and also consider a more absorptive case, $1.5+i$, to see the impact of increasing $k$. We also include $3+i$ to see the impact of increasing $n$. Fig.~\ref{fig:Z11_N12_ang} shows that the slopes of the forward scattering and the polarization in the regions near $90^{\circ}$ differ only for large $\xenc$. In particular, when $\xenc=35$ (Fig.~\ref{fig:Z11_N12_ang}d), $Z_{11}^{*}$ of $m=1.5+0.01i$ maintains its forward-scattering profile, while the other two show a minimum at $\theta \sim 70^{\circ}$ with a slow, rising slope for $\theta>70^{\circ}$. For $N_{12}$ with $\xenc=35$ (Fig.~\ref{fig:Z11_N12_ang}h), the magnitude of $N_{12}$ is $\lesssim 0.1$, while the more absorptive cases show $N_{12} \sim 0.75$. 

\begin{figure}
    \centering
    \includegraphics[width=\columnwidth]{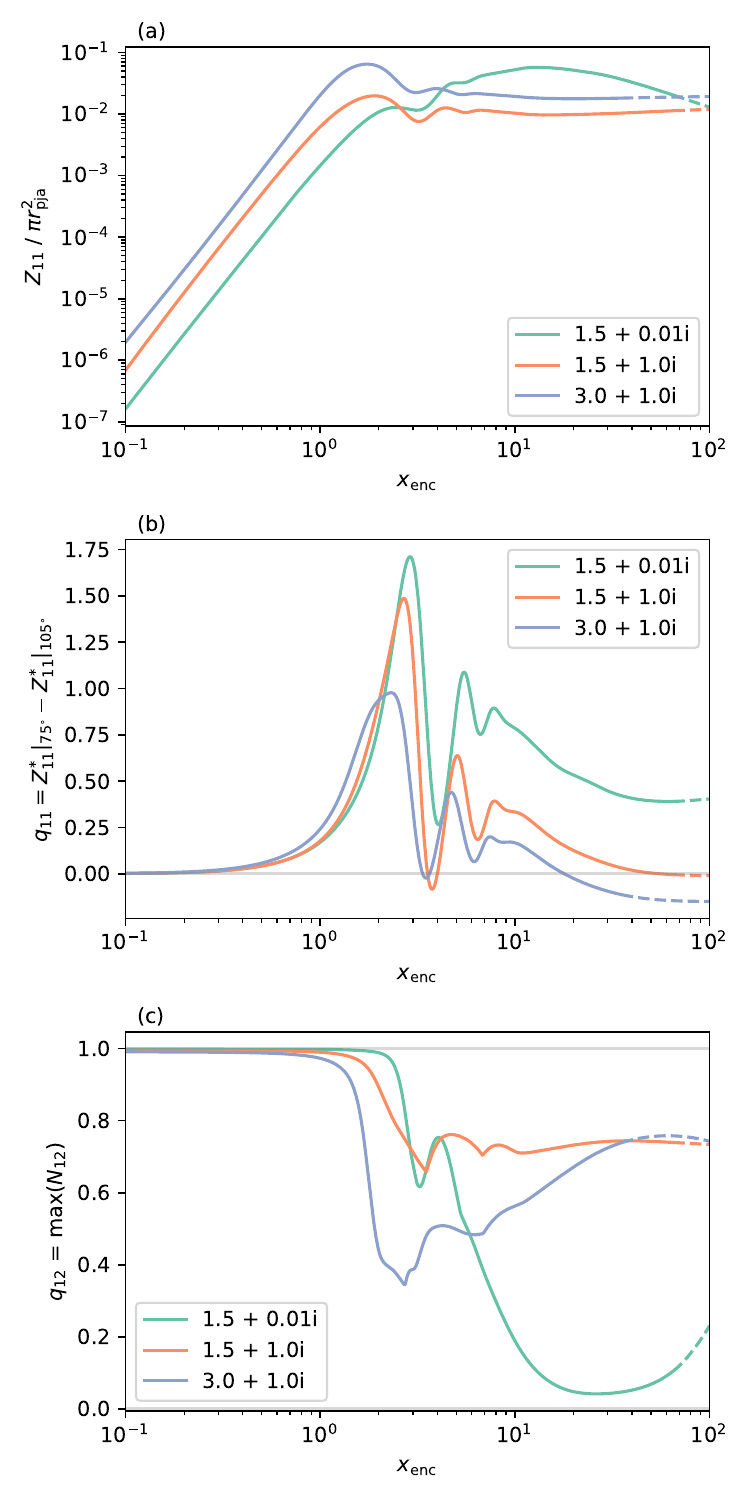}
    \caption{
        The phase function and maximum polarization fraction depends on $\xenc$ differently for different $m$.
        Panel a: $Z_{11}$ at $\theta=90^{\circ}$ as a function of $\xenc$ for different $m$ matching Fig.~\ref{fig:Z11_N12_ang}. The value is normalized by $\pi \rpja^{2}$ for easier visualization and the units are in ster$^{-1}$. 
        Panel b: The slope of the phase function $q_{11}$ (Eq.~\ref{eq:zeta_11}). Panel c: The maximum of $N_{12}$ along $\theta$ denoted as $q_{12}$ (Eq.~\ref{eq:zeta_12}). 
        For all panels, $\xenc$ beyond the limit of the original training data is shown in dashed lines to assess reliability of extrapolation. 
    }
    \label{fig:xenc_zeta}
\end{figure}

We next inspect the dependence on $\xenc$ in more detail. To characterize how $Z_{11}^{*}$ shifts its slope with increasing $x$, we define
\begin{align} \label{eq:zeta_11}
    q_{11} \equiv Z_{11}^{*}(\theta=75^{\circ}) - Z_{11}^{*}(\theta=105^{\circ}) \text{ ,} 
\end{align}
which provides a handle on the slope near $\theta=90^{\circ}$. 
For $N_{12}$, because the major change is the peak polarization, we define
\begin{align} \label{eq:zeta_12}
    q_{12} \equiv \text{max}(N_{12})
\end{align}
which represents the maximum across $\theta$ for convenience. 
Fig.~\ref{fig:xenc_zeta}b and c shows $q_{11}$ and $q_{12}$ as a function of $\xenc$ for various $m$. 
Clearly, when grains are small ($\xenc < 1$), $q_{11} \sim 0$ because of the symmetric phase function, while $q_{12} \sim 1$ from the fullly polarized side scattering. The values are similar regardless of $m$. 
In the intermediate size regime ($1 < \xenc < 10$), $q_{11}$ and $q_{12}$ exhibit strong oscillations. Once grains are large, $\xenc > 10$, $q_{11}$ for different $m$ follow distinct tracks. $q_{11}$ of $m=1.5+0.01i$ has the largest positive value meaning a steep slope at side scattering (Fig.~\ref{fig:Z11_N12_ang}d). When $m$ is increased to $1.5+i$, $q_{11}$ decreases and reaches nearly $0$. An increase of the real part to $3+i$ further decreases $q_{11}$ to negative values. 

For $q_{12}$ (Fig.~\ref{fig:xenc_zeta}c), all cases of $m$ overlap when $\xenc<1$. For the large-size regime ($\xenc>10$), the low-$k$ case has drastically lower $q_{12}$ compared to the other two cases with higher $k$ (Fig.~\ref{fig:xenc_zeta}c). As demonstrated in Fig.~\ref{fig:Z11_N12_ang} (g, h), grains whose $\xenc \gtrsim 1$ show distinct $N_{12}$.

\begin{figure*}
    \centering
    \includegraphics[width=\textwidth]{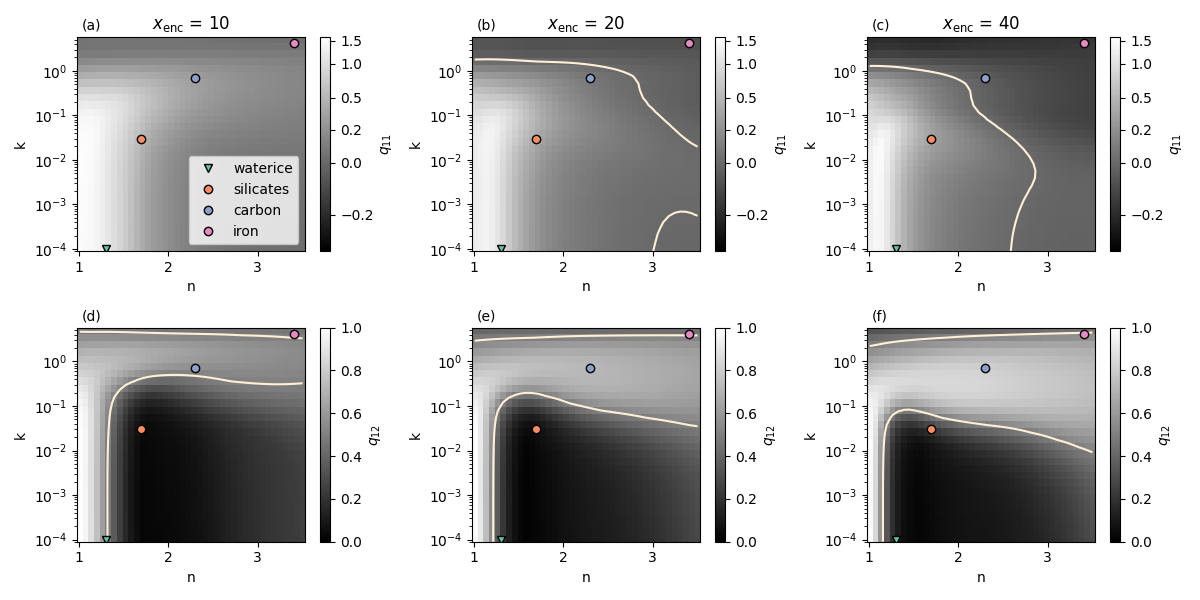}
    \caption{
        A broad exploration in $n$ and $k$ showing different phase functions and polarization fraction in specific regimes.
        Top panels: the values of $q_{11}$ that characterize the slope of $Z_{11}$ near side scattering (Eq.~\ref{eq:zeta_11}), as a function of $n$ and $k$. The contour marks where $q_{11}=0$. 
        Bottom panels: the values of $q_{12}$ that are the peak of $N_{12}$ (Eq.~\ref{eq:zeta_12}), as a function of $n$ and $k$. The contour is where $q_{12}=0.5$. The columns from the left to right correspond to different grain sizes, $\xenc=10$, 20, and 40. 
        In each panel, we show the representative $n$ and $k$ for silicates, carbon, and iron at 1~$\mu$m. Water ice has $k \sim 2 \times 10^{-6}$, which is beyond this plot and is thus represented by an upper limit. 
    }
    \label{fig:nk_zeta}
\end{figure*}

To understand better the effects of refractive index, we fix a few $\xenc$ and survey $q_{11}$ and $q_{12}$ for a broad range of $n$ and $k$ in Fig.~\ref{fig:nk_zeta}. 
As a reference, we show representative refractive indices of silicates \citep{Draine2003ARA&A..41..241D}, amorphous carbon \citep{Zubko1996MNRAS.282.1321Z}, and iron \citep{Henning1996A&A...311..291H} at $\lambda=1$~$\mu$m, which are $1.7+0.03i$, $2.3+0.7i$, and $3.4+4.1i$, respectively. 
Water ice has a refractive index of $\sim 1.3+2 \times 10^{-6}i$ at the same wavelength \citep{Warren2008JGRD..11314220W}, where $k$ is much lower than the training space of \texttt{glitterin}. 

Fig.~\ref{fig:nk_zeta}a shows that when $\xenc=10$, $q_{11}$ is generally larger for $n<1.5$ and $k<1$. However, none of the combinations of $n$ or $k$ can produce $q_{11}<0$. For polarization (Fig.~\ref{fig:nk_zeta}d), $q_{12}$ is greater than 50\% only when $n<1.3$. For $n>1.5$, $q_{12}$ is low when $k<0.1$ and is high when $k>0.3$. For $\xenc=20$ (Fig.~\ref{fig:nk_zeta}b), $q_{11}$ becomes less than 0 for $k \gtrsim 2$ and the region of $q_{11} < 0$ is even broader for the larger $\xenc=40$ case (Fig.~\ref{fig:nk_zeta}c). For their $N_{12}$, Fig.~\ref{fig:nk_zeta} (e and f) show that the high $k \sim 1$ is what allows high polarization.
Clearly, it is the high $k$ regime that permits $q_{11} < 0$, while maintaining high $N_{12}$. We can immmediately identify that out of the materials considered here, iron is easily in this regime, which we further analyze in Sec.~\ref{sec:application}.

\subsection{Effects of a Size Distribution} \label{sec:effects_of_size_distribution}

We have shown that grains need to be relative large for $Z_{11}^{*}$ to show the broad, increasing backscattering slope. However, since the phase functions have a sensitive dependence on the grain size, we analyze the effect of a size distribution and ask if the feature could be overwhelmed by grains of other sizes. It is beneficial to first analyze the size dependence of $Z_{11}$ from $\texttt{glitterin}$.

\begin{figure*}
    \centering
    \includegraphics[width=\textwidth]{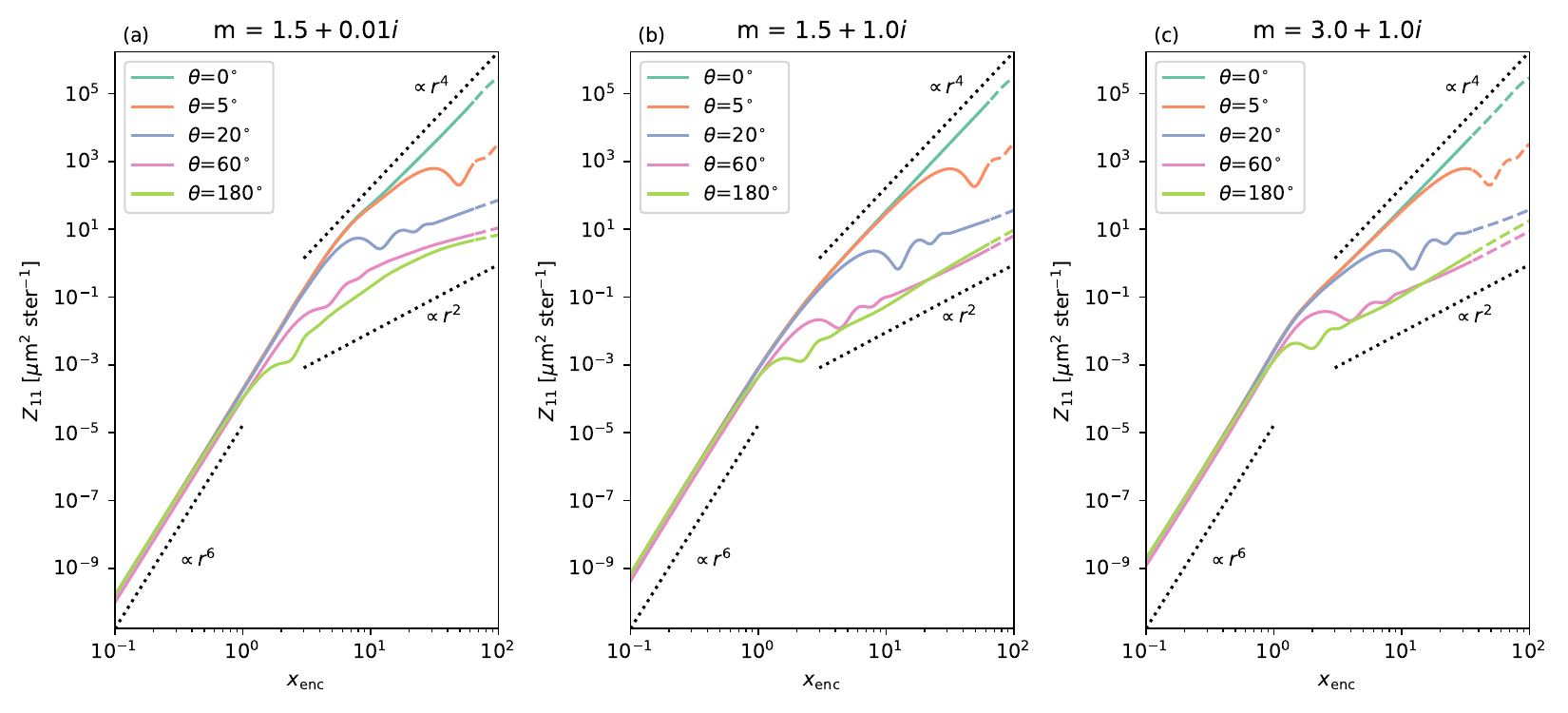}
    \caption{
        The phase function acts as a size filter with the largest grains dominating the forward scattering, intermediate-size grains dominating side scattering, and the smallest grains contributing little for a standard power-law size distribution.
        Panels a, b, and c show $Z_{11}$ at various $\theta$ as a function of $\xenc$ assuming $\lambda=1$~$\mu$m. Each panel adopts a different $m$. $Z_{11}$ scales with grain size differently at different $\theta$. 
    }
    \label{fig:Z11_m}
\end{figure*}

Fig.~\ref{fig:Z11_m} shows the value of $Z_{11}$ as a function of $\xenc$ at various $\theta$ for different cases of $m$ at a fixed $\lambda=1$~$\mu$m. For Rayleigh scattering, $\Csca \propto r^{6}$ and the $\theta$ dependence is simply $Z_{11} \propto 1 + \cos^{2} \theta$ which is relatively uniform. This means $Z_{11} \propto r^{6}$ for all $\theta$ and all cases of $m$. For grains beyond $\xenc \sim 1$, the size dependence is drastically different for each $\theta$. At forward scattering, $\theta=0^{\circ}$, $Z_{11} \propto r^{4}$, which is understandable from the well-known relation $Z_{11}(0) = (\lambda/2\pi)^{2} r^{4} / 4$ from Fraunhofer diffraction of a circular aperature with radius $r$ \citep[e.g.][]{Heinson2016JGRD..121..682H}. As $\theta$ increases, the $r$-dependence breaks away from $r^{4}$ and instead generally follows $r^{2}$ which resembles the geometric cross-section. 

To consider a size distribution, let $n_{d}(r) dr$ be the number of grains with $\renc$ between $r$ to $r+dr$ within a unit volume (for brevity, we drop the subscript ``enc" when denoting the size distribution). We assume the typical power-law size distribution
\begin{align}
    n_{d}(\renc) = n_{c} \bigg( \frac{\renc}{r_{c}} \bigg)^{-p}
\end{align}
with a minimum and maximum cut-off enclosing radius, $r_{\text{min}}$ and $r_{\text{max}}$, respectively. The value $n_{c}$ is a constant representing the characteristic number density per $r$ at a reference grain radius $r_{c}$. Note that $n_{d}$ has units of cm$^{-4}$, where as $N_{d}$ has units of cm$^{-3}$ (Eq.~\ref{eq:radiation_transfer}). 
For convenience, we define $\xmin$ and $\xmax$ as the size parameters corresponding to $\rmin$ and $\rmax$, respectively (Eq.~\ref{eq:size_parameter}). The emergent intensity $(I,Q)$ requires modifying Eq.~\ref{eq:emergent_IQ} to
\begin{align} \label{eq:flux_int_n_Z_da}
    \begin{pmatrix}
        I \\
        Q
    \end{pmatrix}
    = \Delta s I_{\text{inc}}
    \int_{\rmin}^{\rmax} n_{d}(r) 
    \begin{pmatrix}
       Z_{11} \\
       Z_{12}
    \end{pmatrix}
    d r
\end{align}
where $Z_{11}$ and $Z_{12}$ depends on both $\theta$ and $\renc$.

To compare how each grain contributes to the emergent intensity in an integral like Eq.~\ref{eq:flux_int_n_Z_da}, it is more beneficial to compare the sizes in log space, i.e., $n_{d}(r) Z_{11} dr = n_{d}(r) Z_{11} r d \ln r$. We thus define the size contribution measure by 
\begin{align} \label{eq:size_contribution_measure}
    S_{11} \equiv n_{d}(r) Z_{11} r \text{ .}
\end{align}
In cgs units, $S_{11}$ is in units of cm$^{-1}$ ster$^{-1}$. 
With $S_{11}$, we can compare the contribution to the emergent intensity for different grain sizes without the need to consider limits in the integration.

\begin{figure*}
    \centering
    \includegraphics[width=\textwidth]{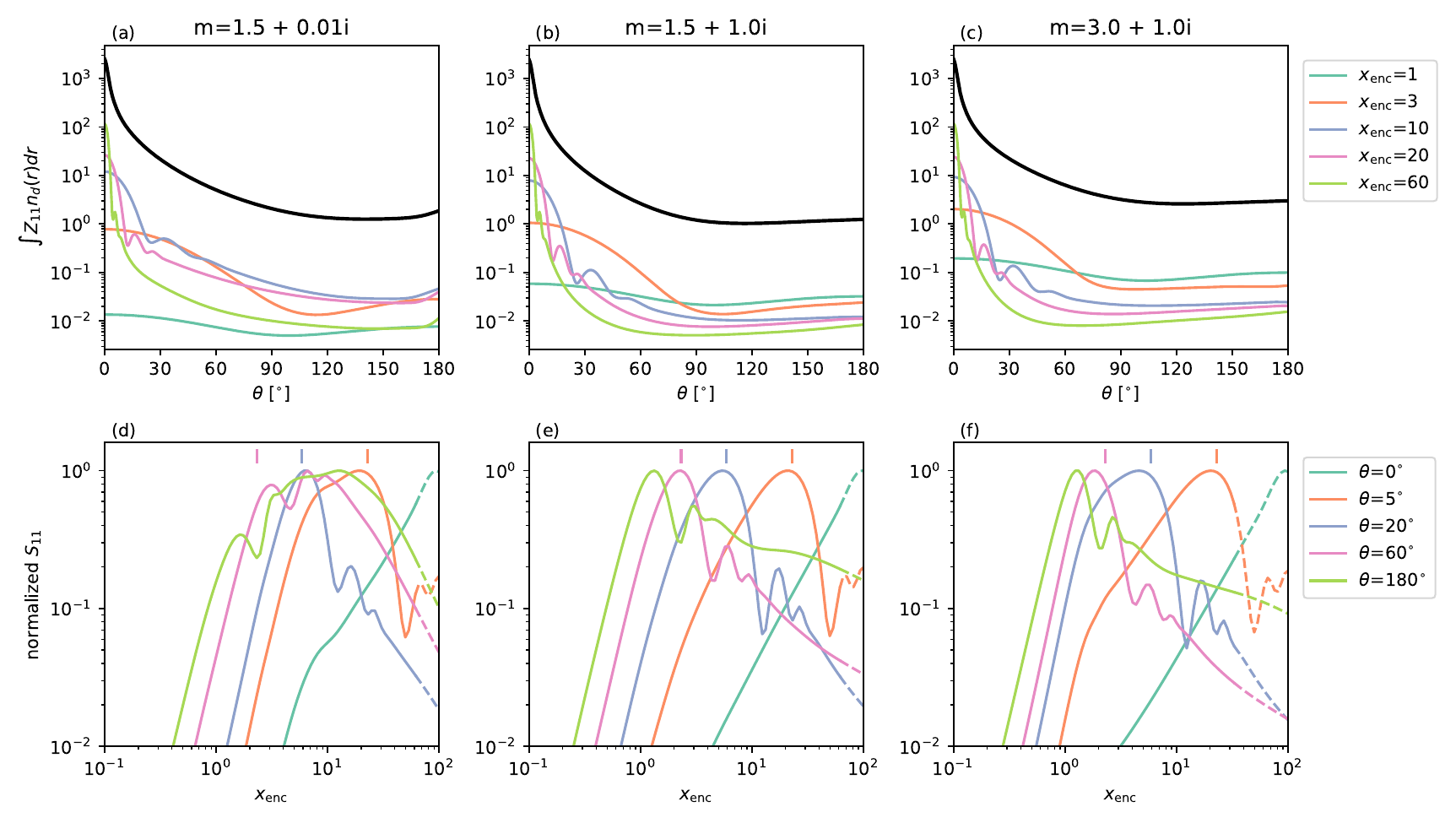}
    \caption{The effects of a size distribution on the phase functions observed. Top panels: The black curves represent $Z_{11}$ integrated over a size distribution with a minimum and maximum $\xenc=0.1$ and 100, respectively. The colored curves represent individual $Z_{11} n(r) r d \ln r$ at various $\xenc$ with $d\ln r=0.07$. The units are in cm$^{-2}$ ster$^{-1}$ by adopting $\lambda=1$~$\mu$m, $n_{c}=10^{9}$~cm$^{-4}$, and $r_{c}=10$~$\mu$m. The columns differ in composition. 
    Bottom panels: The $S_{11}$ as a function of $\xenc$ at various $\theta$. Each profile is normalized by its own peak, which shows the range in $\xenc$ that contributes most to the scattered light at a given $\theta$. The dashed lines mark where the $\xenc$ is greater than the original training data of \texttt{glitterin}. 
    The colored vertical lines corresponds to the expected peak contributing grain size estimated from Eq.~\ref{eq:xpeak_fraunhofer} based on Fraunhofer diffraction and are the same for each panel. 
    }
    \label{fig:S11_avg}
\end{figure*}

The top row of Fig.~\ref{fig:S11_avg} compares the total integral over a size distribution against the contribution from individual sizes. We first examine the intermediate case, $m=1.5+i$ (Fig.~\ref{fig:S11_avg}b), which shows a simpler pattern than the low-$k$ case (Fig.~\ref{fig:S11_avg}a).
Clearly, the largest grains only dominate at small $\theta$ and do not contribute significant flux towards side or backscattering. The $\xenc=20$ grains dominate $\xenc=100$ at all angles beyond $\theta \sim 3^{\circ}$, but are weak to the $\xenc=10$ grains at angles beyond $\theta \sim 10^{\circ}$, and so on. The $\xenc=1$ grains dominate $\theta \gtrsim 90^{\circ}$ and no other smaller grains dominate. 

The reason is a natural extension of the well-known rule of thumb where the grains with sizes comparable to the observing wavelength dominate a given image \citep[e.g.][]{Hughes2018ARA&A..56..541H}. In the case of scattering phase functions, different $\theta$ shows different size dependencies (Fig.~\ref{fig:Z11_m}). For an intuitive diagnostic, Fig.~\ref{fig:S11_avg}e shows $S_{11}$ as a function of $\xenc$, but sampled at various $\theta$ and normalized by its peak. The location of the peak corresponds to the grain size that dominates the intensity. 

In the regime when $\xenc \ll 1$, $Z_{11} \propto r^{6}$ at all $\theta $ (Fig.~\ref{fig:Z11_m}) resulting in a steep increase of $S_{11} \propto r^{3.5}$ (Eq.~\ref{eq:size_contribution_measure}). Clearly, grains much smaller than $\lambda$ cannot contribute much to the scattered light with the typical $p=3.5$ size distribution. In order for the smallest grains to dominate, one would require drastically more small grains with $p \geq 7$.

For the grains that are comparable to and larger than $\lambda$, scattering is anisotropic depending on the size. At forward scattering, where $Z_{11} \propto r^{4}$, it is the largest grains that dominate, since $S_{11} \propto r^{1.5}$. In the other extreme where $Z_{11} \propto r^{2}$, we have $S_{11} \propto r^{-0.5}$, meaning larger grains have diminishing contribution to the scattered light. Thus, at a given $\theta$, the point where $Z_{11}$ begins to follow $r^{2}$ determines the grain size that contributes most. 

From Fig.~\ref{fig:S11_avg}b, at $\theta=5^{\circ}$, the $\xenc \sim 20$ grains dominate. Although grains larger than $\xenc=20$ exist and their individual $Z_{11}$ at the same $\theta$ is greater, they are too few in number to contribute significantly to the intensity. From the same reasoning, one can see that at $\theta=20^{\circ}$, $60^{\circ}$, and $180^{\circ}$, it is the grains with $\xenc \sim 5$, $2$, and $1$ that dominate, respectively.

For small $\theta$, one can make a simple analytical estimate using Fraunhofer diffraction of a circular obstacle \citep[e.g.][]{Hedman2009ApJ...693.1749H}:
\begin{align}
    Z_{11} \propto \frac{ r^{2} J_{1}^{2}(x\sin \theta)}{\sin^{2} \theta}
\end{align}
where $J_{1}$ is the Bessel function of the first kind of order $1$. Following \cite{Hedman2015ApJ...811...67H}, $J_{1}$ diminishes quickly when its argument is $\gtrsim 2$, meaning the grain size contributing the most to $S_{11}$ (for $p \sim 3$ broadly) is simply
\begin{align} \label{eq:xpeak_fraunhofer}
    x_{\text{peak}} \sim \frac{2}{ \sin \theta} \text{ .}
\end{align}
For $\theta=5^{\circ}$, $20^{\circ}$ and $60^{\circ}$, $x_{\text{peak}} \sim 23$, $6$ and $2$, which is fairly similar to the irregularly shaped grains of $\texttt{glitterin}$. Fig.~\ref{fig:S11_avg} shows the estimate using Eq.~\ref{eq:xpeak_fraunhofer} as a reference for $\theta$ up to $60^{\circ}$. 

From this aspect, the phase function can be thought of as a size filter. The largest grains dominate the scattering at smallest $\theta$, the intermediate grains dominate side scattering, and only the $\xenc \sim 1$ dominate backscattering. The fact that $Z_{11}$ of $\xenc=1$ is relatively flat and that it dominates beyond $\theta \geq 90^{\circ}$ is in part why $\int n_{d}(r) Z_{11} dr$ can appear flat in the backscattering half. 

The refractive index can impact the details of which sizes dominate the size-integrated phase function. 
Fig.~\ref{fig:S11_avg}c shows the case for $m=3+i$ which is qualitatively similar to the $m=1.5+i$ case where the forward scattering is dominated by the largest grains (e.g., $\xenc=60$), then to progressively decreasing $\xenc$ with increasing $\theta$ until the $\xenc=1$ grains dominate $\theta \geq 70^{\circ}$. Fig.~\ref{fig:S11_avg}f shows the normalized $S_{11}$ at various $\theta$, showing a similar pattern like Fig.~\ref{fig:S11_avg}e. 

The case with $m=1.5+0.01i$ differs from the previous two examples. Fig.~\ref{fig:S11_avg}a shows a $\int Z_{11} n_{d}(r) dr$ that continually decreases with increasing $\theta$ until $\theta \sim 160^{\circ}$ after which the profile shows a backscattering peak. By inspecting $S_{11}$ (Fig.~\ref{fig:S11_avg}d), while the smaller $\theta$ remains dominated by the larger grains (just like $m=1.5+i$ and $3+i$), beyond $\theta=10^{\circ}$, the profile is completely dominated by $\xenc=10$ grains. The $\xenc=1$ grains, which dominated $\int n_{d}(r) Z_{11} dr$ when $\theta \geq 90^{\circ}$ for the previous cases, cannot compete with the $\xenc$ grains at any $\theta$ for this $m$. 

The normalized $S_{11}$ for the low-$k$ case (Fig.~\ref{fig:S11_avg}d) is intriguing. Near forward scattering, like $\theta=0^{\circ}$, $5^{\circ}$, and $20^{\circ}$, the $\xenc$ of the dominating grains decreases, like the previous higher $k$ cases. However, for $\theta=60^{\circ}$, there are two major peaks at $\xenc \sim 6$ and 2. The peak at $\xenc=2$ is reminiscent of the previous higher $k$ cases for the same $\theta$, but it is the new peak at $\xenc \sim 6$ that dominates the $S_{11}$ at $\theta=60^{\circ}$. Similarly, for $\theta=180^{\circ}$, the peak at $\xenc=1$, which had originally dominated the higher $k$ cases (Fig.~\ref{fig:S11_avg}e, f), is no longer the dominant peak and instead relinquishes this role to the new peak at $\xenc \sim 10$. This qualitatively new behavior of $m=1.5+0.01i$ is why the $\xenc \sim 10$ grains generally dominate all $\theta$ beyond $\sim 10^{\circ}$ (Fig.~\ref{fig:S11_avg}a). 

\subsection{Effects of Removing the Smallest Grains} \label{sec:removing_smallest_grains}

\begin{figure*}
    \centering
    \includegraphics[width=\textwidth]{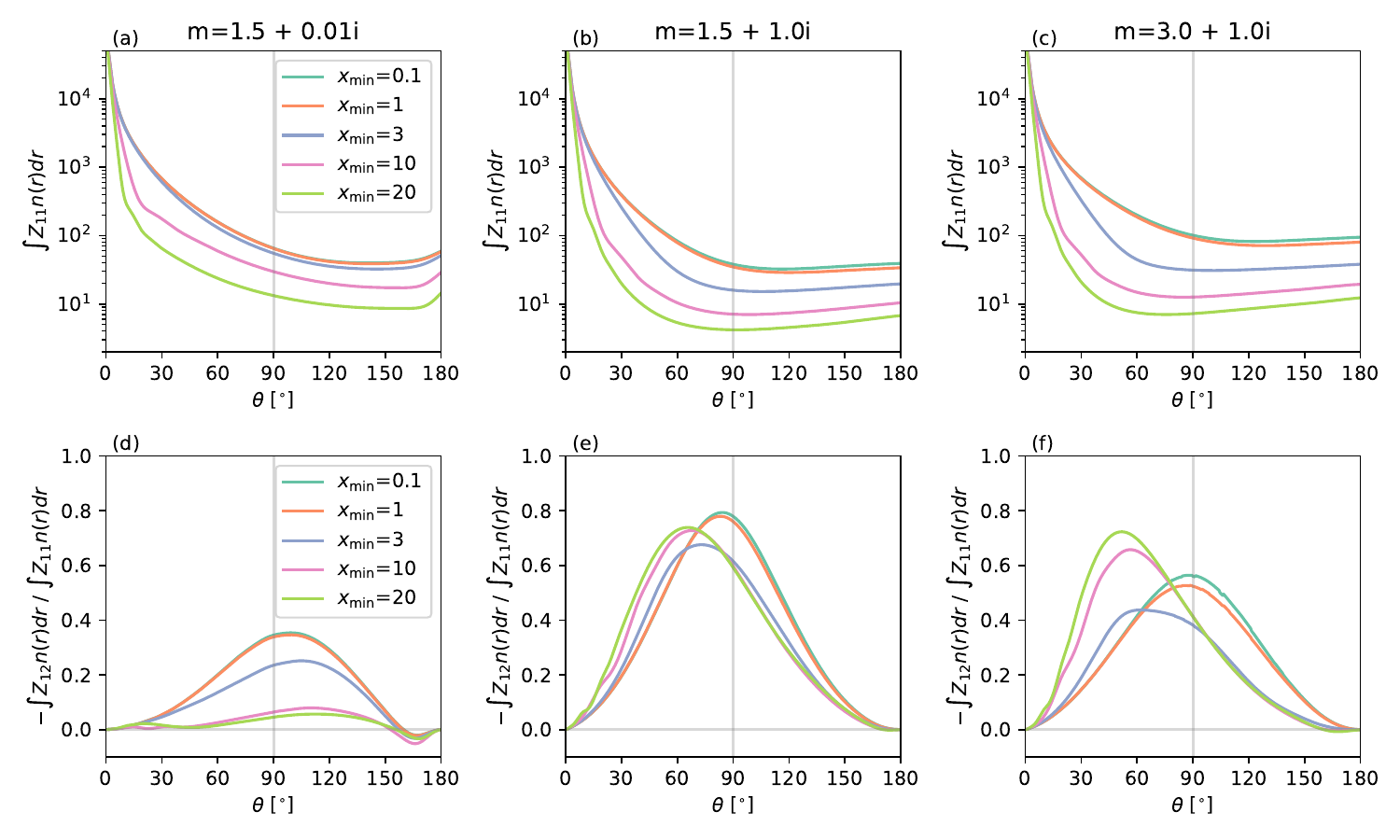}
    \caption{
        Removing small grains impacts both the phase function and polarization fraction.
        Top panels: The scattering cross-section integrated over the size distribution $\int Z_{11} n_{d}(r) dr$ in units of cm$^{2}$ ster$^{-1}$, as a function of scattering angle. Each differs by the minimum grain size parameterized by $\xmin$ shown in the legend.
        Bottom panels: The resulting polarization fraction after incorporating a size distribution. 
    }
    \label{fig:xmin_Z11_N12}
\end{figure*}

It is now simple to understand the effects of removing the smallest grains. Fig.~\ref{fig:xmin_Z11_N12} shows the phase function for different $m$ integrated over the size distribution down to $\xmin=0.1$ and we remove small grains by increasing $\xmin$ (while keeping $n_{0}$ fixed for all cases). Consider $m=1.5+0.01i$ (Fig.~\ref{fig:xmin_Z11_N12}a). When $\xmin=1$ or $3$, the phase function does not differ from $\xmin=0.1$ significantly, since the $\xenc<3$ grains do contribute significantly (Fig.~\ref{fig:S11_avg}). When $\xmin=10$ and eventually 20, we can see a general decrease, since those scattering angles are dominated by the grains nearest to $\xenc \sim 10$ (Fig.~\ref{fig:S11_avg}d). However, near forward scattering, like $\theta < 5^{\circ}$, the phase function remains similar even with $\xmin=20$, because any smaller grain do not contribute significantly at those angles. 

The effect is similar for the other two $m$ cases (Fig.~\ref{fig:xmin_Z11_N12}b, c). As small grains are removed with increasing $\xmin$, $\int Z_{11} n(r) dr$ drops everywhere except near forward scattering. Futhermore, the gentle increasing slope that is characteristic of large $\xenc$ with high $k$ (Fig.~\ref{fig:Z11_N12_ang}) only emerges when a sufficient amount of small grains are removed, e.g. when $\xmin=10$ or $20$. Since $\xenc=1$ grains dominate $\theta \geq 90^{\circ}$ and they are too small to show strong forward scattering (Fig.~\ref{fig:Z11_N12_ang}b), the inclusion of those grains flattens $\int Z_{11} n_{d}(r) dr$ at those $\theta$. From the same reasoning, the negative $q_{11}$ for $\int Z_{11} n(r) dr$ requires the removal of $\xenc \sim 3$ (Fig.~\ref{fig:S11_avg}b, c). 

The bottom panels of Fig.~\ref{fig:xmin_Z11_N12} show the polarization integrated over the size distribution for each $m$. Removing the smallest grains, e.g. by changing $\xmin=0.1$ to 1, does not alter the polarization significantly, as expected, and the polarization curve peaks near $\theta=90^{\circ}$. Once grains with $\xenc \sim 1$ are removed (like for $\xmin=10$ or 20), then the polarization curve changes drastically and predominantly follows the behavior of the smallest available grains (Fig.~\ref{fig:Z11_N12_ang}). Thus, for both the phase function and polarization curve, we require the removal of grains with $\xenc$ up to 1 in order to see the larger grains that exhibits distinctive $q_{11}$ and $q_{12}$ for various $m$ (Sec.~\ref{sec:effects_of_composition}). 

\subsection{Impacts of Disk Inclination} \label{sec:effects_of_inclination}

In reality, debris disks are usually inclined to an observer which limits the accessible $\theta$. For an inclination $i$ ($i=0$ is face-on), the minimum and maximum $\theta$ are simply $90^{\circ}-i$ and $90^{\circ}+i$, respectively \citep[e.g.][]{Stark2014ApJ...789...58S, Milli2017A&A...599A.108M}. 
It is also straightforward to understand the impacts of inclination using Fig.~\ref{fig:S11_avg} following Sec.~\ref{sec:effects_of_size_distribution}.  
Without access to small $\theta$, observations are less sensitive to the larger end of the size distribution. Using $m=1.5+1i$ as an example, if the smallest $\theta$ is $10^{\circ}$ (i.e., $i=80^{\circ}$), Fig.~\ref{fig:S11_avg}b shows that the large grain $\xenc=60$ cannot compete with the $\xenc=10$ grains. Therefore, resolved phase functions of such disks cannot confirm or rule out $\xenc=60$ grains if there exists grains smaller than that. 
A lack of access to large $\theta$ is not as impactful, since the $\xenc=1$ grains (or the minimum grains; Sec.~\ref{sec:removing_smallest_grains}) dominate the entire side-scattering to backscattering regime.

\subsection{Flux Density Model} \label{sec:flux_density_model}

We now consider a disk model to produce the flux density spectrum. 
We continue to use the same power-law size distribution where $n_{d}(r) d r\propto r^{-3.5} dr$ and also include a spatial dependence. We adopt 
\begin{align} \label{eq:number_density_of_disk}
    n_{d}(R,\Phi,z,\renc) = n_{c} P(R) e^{-\frac{1}{2} (\frac{z}{H})^{2}} \bigg(\frac{\renc}{r_{c}}\bigg)^{-3.5}
\end{align}
where $R$ is the disk radius, $\Phi$ is the disk azimuth and $z$ is the vertical coordinate.
Eq.~\ref{eq:number_density_of_disk} describes an axisymemtric disk with a Gaussian scale height $H$ whose radial dependence is captured by a dimensionless profile $P(R)$. We adopt the double power-law
\begin{align} \label{eq:P_double_powerlaw}
    P(R) \equiv \bigg[ 
        \bigg( \frac{R}{R_{c}} \bigg)^{-2\alpha_{\text{in}}} 
        + \bigg( \frac{R}{R_{c}} \bigg)^{-2 \alpha_{\text{out}}}
    \bigg]^{-1/2}
\end{align}
where $R_{c}$ is the characteristic radius of the ring, $\alpha_{\text{in}}$ is the power-law dependence interior to the ring, and $\alpha_{\text{out}}$ is the power-law dependence exterior to the ring \citep{Augereau1999A&A...348..557A, Ren2019ApJ...882...64R}. The scale height can depend on $R$, but for simplicity, we assume that the aspect ratio $h \equiv H/R$ is a constant following past work \citep{Chen2020ApJ...898...55C, Kueny2026ApJ..1001..189K}. It is convenient to define $\hat{R} \equiv R / R_{c}$.

Instead of solving for the scattered light and thermal emission by numerical integration along the line of sight as is often done, we derive simple semi-analytical solutions by assuming the disk is optically thin at all wavelengths, vertically thin, and isothermal. The applicability to HR~4796A and derivation are further explained in Appendix~\ref{sec:semianalytical_solutions_scattering_thermal}. 
The solution to the scattered light\footnote{Since the disk can exhibit scattered light and thermal emission, we will use the superscript ``$(s)$'' or ``$(t)$" to clarify that the flux density only considers scattered light or thermal emission from the disk throughout the paper.} is 
\begin{align} \label{eq:Fnu_s}
    F_{\nu}^{(s)} = F_{\nu}^{*}
    &\times \sqrt{2 \pi} n_{c} h R_{c} \int_{0}^{\infty} P d \hat{R} \nonumber \\
    &\times \int_{\rmin}^{\rmax} \int Z_{11}(\theta) d \Phi \bigg( \frac{r}{r_{c}} \bigg)^{-3.5} d r
\end{align}
where $F_{\nu}^{*}$ is the flux density from the star as seen by the observer
\begin{align} \label{eq:stellar_flux_density}
    F_{\nu}^{*} \equiv \pi \bigg( \frac{R_{*}}{D} \bigg)^{2} B_{\nu}(T_{*})
\end{align}
from distance $D$ and $T_{*}$ is the temperature of the star. The integral $\int_{0}^{\infty} P d \hat{R}$ is a dimensionless factor that can be integrated numerically given its parameters for $P$ (Eq.~\ref{eq:P_double_powerlaw}) and does not rely on other factors like the viewing geometry. The integral over $Z_{11}$ is the only quantity that depends on the viewing geometry through 
\begin{align}
    \cos \theta = - \sin i \cos \Phi
\end{align}
where the disk is inclined such that $\Phi=0$ is along the far side (Appendix~\ref{sec:sampling_method}).

The thermal emission is relatively straightforward:
\begin{align} \label{eq:Fnu_t}
    F_{\nu}^{(t)} = \frac{1}{D^{2}} 
    (2\pi)^{\frac{3}{2}} n_{c} h R_{c}^{3} &B_{\nu}(T) \int_{0}^{\infty} P \hat{R}^{2} d \hat{R} \nonumber \\
    &\times \int_{\rmin}^{\rmax} \Cabs \bigg( \frac{r}{r_{c}} \bigg)^{-3.5} dr 
\end{align}
where $\int_{0}^{\infty} P \hat{R}^{2} d \hat{R}$ is another dimensionless factor that can be integrated numerically.

\section{Application to HR 4796A} \label{sec:application}
HR~4796A is a young A0 star with a well-known debris disk that has been extensively studied across multiple wavelengths \citep{Jura1991ApJ...383L..79J, Stauffer1995ApJ...454..910S}
We use a distance of 72.248~pc \citep{Gaia2023A&A...674A...1G}. 
The disk is inclined and we adopt an inclination of $i=76.5^{\circ}$ \citep[e.g.][]{Milli2017A&A...599A.108M, Chen2020ApJ...898...55C, Arriaga2020AJ....160...79A, Kueny2026ApJ..1001..189K}.

This section applies the physical intuition built from Sec.~\ref{sec:methods} to HR~4796A. 
Sec.~\ref{sec:HR4796_phase_function_modeling} explains the source of the observed data and explains how we search for a best-fit. Sec.~\ref{sec:HR4796_fitting_results} presents the results, while Sec.~\ref{sec:fitting_composition} connects the measured refractive index to various candidate composition. Sec.~\ref{sec:HR4796_flux_density_modeling} presents the flux density spectrum from optical to millimeter wavelengths and offers context on the different behavior of various materials. 

\subsection{Scattering Phase Function Modeling} \label{sec:HR4796_phase_function_modeling}

We utilize the data from \cite{Kueny2026ApJ..1001..189K} who observed HR~4796A with the 6.5~m Magellan-Clay telescope at Las Campa$\Tilde{\text{n}}$as Observatory. 
Specifically, we utilize the phase function of the Reference Differential Imaging observation (RDI; \citealt{Ruane2019AJ....157..118R}) at $i'$-band ($\lambda=762$~nm) and $z'$-band ($\lambda=909$~nm), whose angular resolutions are 24 and 29~mas, respectively.
By fitting with Legendre polynomials, \cite{Kueny2026ApJ..1001..189K} could infer the scattering phase function ($Z_{11}^{*}$) nonparameterically, offering the most flexibility. For $i'$-band, we set the minimum fractional uncertainty to 10\%, which appears more respesentative of the uncertainty. The small inner-working angle captured the full accessible $\theta$ from $13.5^{\circ}$ to $165.5^{\circ}$.

Additionally, we use the phase function from \cite{Arriaga2020AJ....160...79A} at $K_{1}$-band and along with its polarization ($\lambda=2.05$~$\mu$m). Their $Z_{11}^{*}$ is only reliable between $\theta=20^{\circ}$ to 140$^{\circ}$ (truncated to avoid being near the focal plane mask), while their $N_{12}$ is limited between $\theta=20^{\circ}$ to 120$^{\circ}$ (whose stricter outer truncation is due to non-detection of polarized intensity). We use the originally reported uncertainty and propagate the uncertainty for $N_{12}$. 

Since the disk is inclined, a uniform spatial resolution does not equal a uniform coverage in $\theta$ for each angular quantity. Properly assessing the independent measurements is important in assessing the reduced chi-squared. Appendix~\ref{sec:sampling_method} explains how we sample $\theta$ with a uniform spatial resolution by assuming a geometrically thin, inclined ring.

For the dust properties, we assume a homogeneous dust population of a single power-law size distribution and that the refractive index is constant in the wavelengths considered.
Assuming a homogeneous population as opposed to a population of heterogeneous grains or mixed populations of grains greatly reduces the number of free parameters, which would otherwise require different volume fractions or number densities of each unique dust population and is beyond the scope of this work. By assuming a homogeneous population, we can focus on the effect of refractive index and identify the features of the data that can be explained.

A size distribution is crucial, due to the strongly size-dependent scattering behavior. 
The maximum grain size $\renc$ is fixed at $30$~$\mu$m and we also fix $p=3.5$. 
As demonstrated in Sec.~\ref{sec:methods}, grains that have $\xenc \gg 1$ cannot compete against smaller grains at scattering angles away from forward scattering. Since the inclination of the disk is $\sim 76.5^{\circ}$, the observed scattering angles can only range between $\theta\sim 13.5^{\circ}$ to $166.5^{\circ}$. From Fig.~\ref{fig:S11_avg}, even at $\theta=5^{\circ}$, the grain size that can contribute significantly is $\xenc \sim 20$, which corresponds to $\renc=$~2.4~$\mu$m at $\lambda=762$~nm and $\renc=6.5$~$\mu$m at $\lambda=2.05$~$\mu$m. Therefore, the adopted value of the maximum grain size is a conservative estimate, and the detailed value of the maximum grain size cannot alter the phase function significantly. The minimum enclosing radius $\rmin$ plays a major role and is another free parameter. 
The models are assessed at the same $\theta$ as the data.

\begin{figure}
    \centering
    \includegraphics[width=\columnwidth]{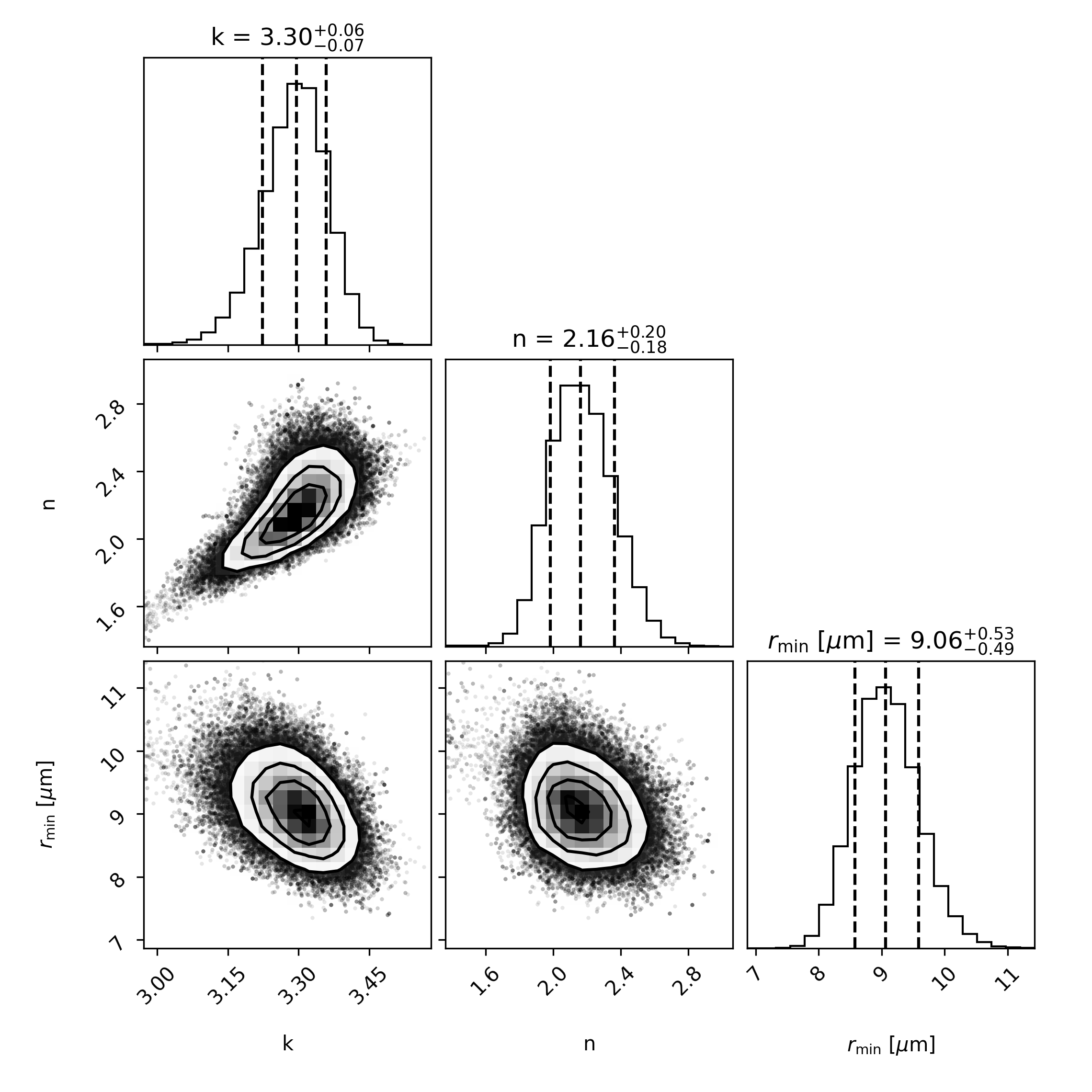}
    \caption{
        The posterior probability distribution from \texttt{emcee}. The best-fit complex refractive index is $n=2.2^{+0.2}_{-0.2}$ and $k=3.30^{+0.06}_{-0.07}$. The best-fit minimum grain size is $\rmin=9.1^{+0.5}_{-0.5}$~$\mu$m defined by $\renc$. For reference, $\rvol=5.6^{+0.3}_{-0.3}$~$\mu$m and $\rpja=7.1^{+0.4}_{-0.4}$~$\mu$m for the best-fit $\rmin$. 
    }
    \label{fig:corner}
\end{figure}

We use $\texttt{emcee}$ to conduct the parameter search using 64 walkers and 3000 steps.
The negative log-likelihood function is defined as 
\begin{align} \label{eq:negative_log_likelihood}
    - \ln L = \frac{1}{2} \sum_{i} \frac{(y_{i} - \hat{y}_{i} )^{2}}{ \delta y_{i}^{2} }
\end{align}
where $i$ iterates through all data points $y_{i}$ representing $Z_{11}^{*}$ and $N_{12}$ at each wavelength and the corresponding uncertainty $\delta y_{i}$. 
Since $r_{\text{min}}$ and $k$ vary across orders of magnitude, we sample in $\ln r_{\text{min}}$ and $\ln k$. 
The final best-fit parameters dispose the first 500 steps as burn-ins. Fig.~\ref{fig:corner} shows the corner plot of its posterior probability distribution. The uncertainty is based on the 16\textsuperscript{th} and 84\textsuperscript{th} percentile. 

\subsection{Results} \label{sec:HR4796_fitting_results}

\begin{figure*}
    \centering
    \includegraphics[width=\textwidth]{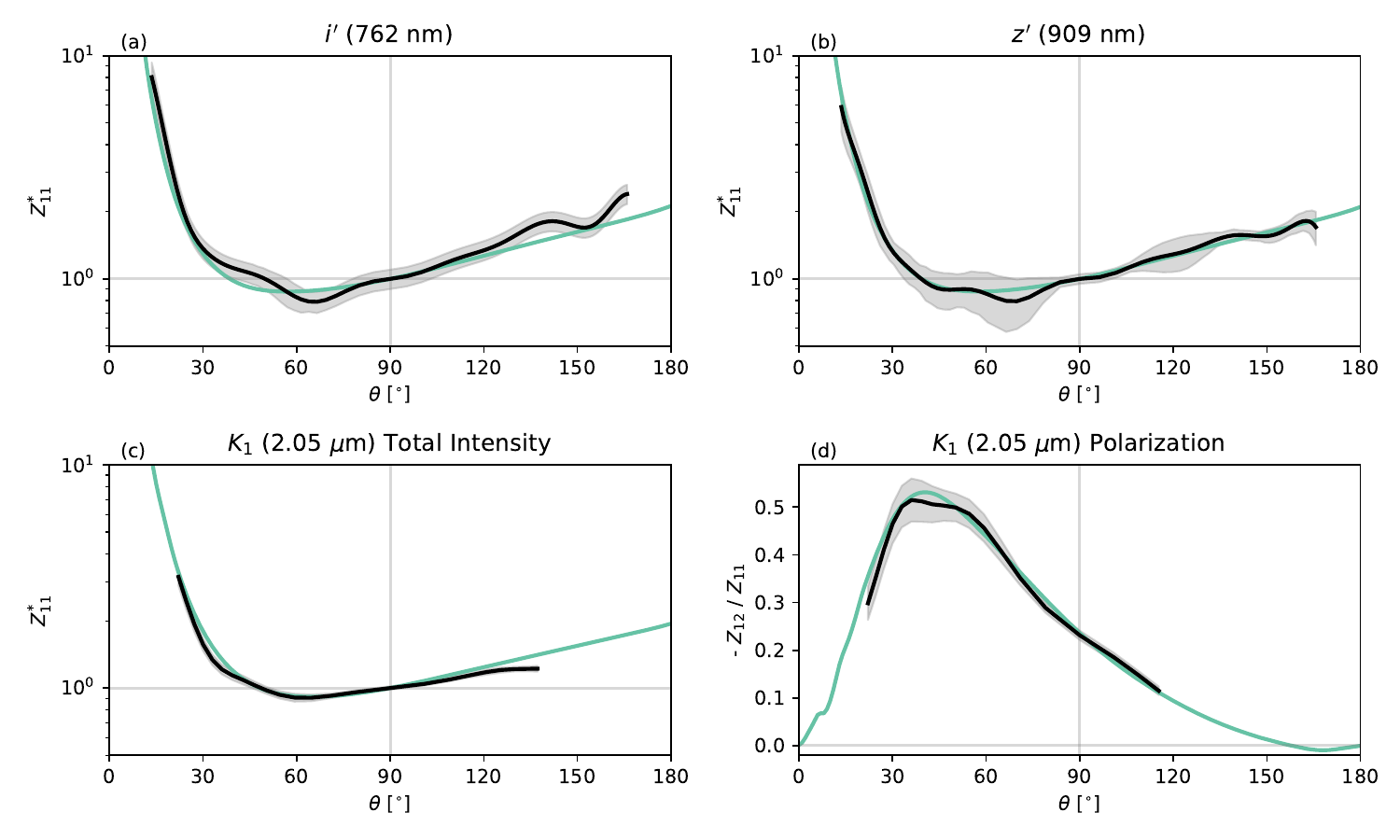}
    \caption{
        Observations compared to the best-fit model angular profiles showing a remarkable match. Panels a, b, and c: the phase functions $Z_{11}^{*}$ at $i'$-band, $z'$-band, and $K_{1}$-band, respectively. Panel d: the polarization at $K_{1}$-band. The black line and shaded gray regions are the data and their $1\sigma$ uncertainties. The green lines are the corresponding models extended to show the full $\theta$ range. 
        The overall $\chi^{2}_{\nu}=1.3$.
    }
    \label{fig:comparison}
\end{figure*}

Fig.~\ref{fig:comparison} shows the best-fit phase function and polarization against the data. 
With the intuition developed in Sec.~\ref{sec:methods}, it is unsurprising that the large $k$ can simultaneously explain the phase function and the polarization in the regime where $\xenc \gg 1$.
As a reference, the best-fit $\rmin=9.1$~$\mu$m corresponds to $\xenc=75$ at $\lambda=762$~nm and $\xenc=28$ at $\lambda=2.05$~$\mu$m. 
The strong forward-scattering peak corresponds to the existence of large grains, while the dip at $\theta=60^{\circ}$ and ensuing increase in backscattering are signatures of high $k$ with a depletion of small grains (Fig.~\ref{fig:xmin_Z11_N12}). The model can fit the large polarization fraction seen at $\lambda=2.05$~$\mu$m even with large grains also because of the high $k$ (Fig.~\ref{fig:nk_zeta}). 

\begin{figure*}
    \centering
    \includegraphics[width=\textwidth]{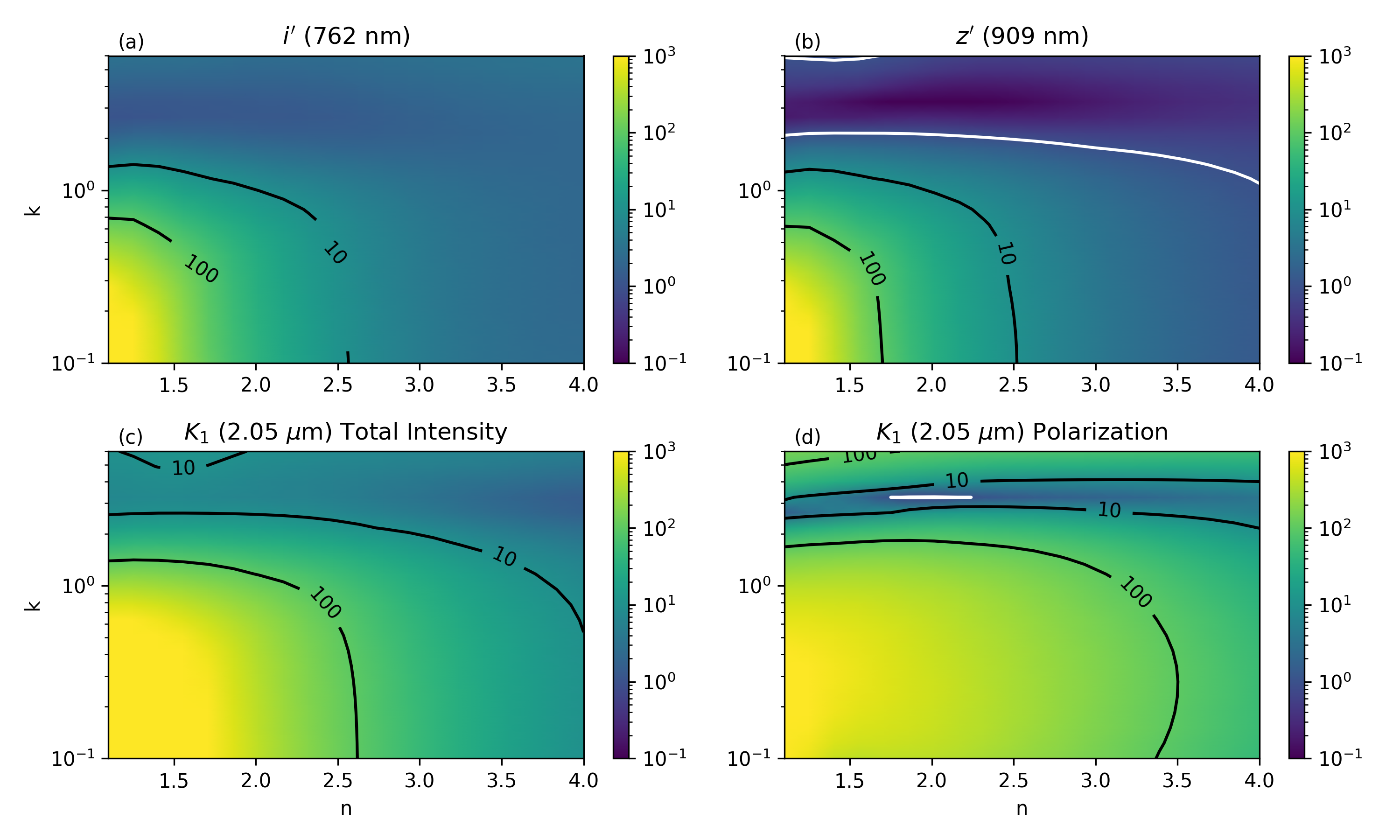}
    \caption{
        The 2D distribution of the reduced chi-squared $\chi^{2}_{\nu}$ for each dataset by varying $n$ and $k$, while fixing $\rmin=9.1$~$\mu$m. Panels a through d compare the models against measured phase functions at $\lambda=762$~nm, $\lambda=909$~nm, $\lambda=2.05$~$\mu$m, and polarization at $\lambda=2.05$~$\mu$m, respectively. All datasets show a minimum that is narrow in $k\sim3$, but wide in $n$. 
    }
    \label{fig:nk_2d}
\end{figure*}

To inspect how the data were able to constrain $n$ and $k$, Fig.~\ref{fig:nk_2d} shows the reduced chi-squared $\chi^{2}_{\nu}$ for each dataset with a fixed $\rmin=9.1$~$\mu$m. The model has 3 free parameters: $\rmin$, $n$, and $k$. The degree of freedom for $N_{12}$ is $N-3$ where $N$ is the number of data points. However, for $Z_{11}^{*}$, there is one fewer degrees of freedom due to normalization, giving $N-4$ degrees of freedom. 
Utilizing $\chi^{2}_{\nu}$ is informative, since it shows approximately what $n+ik$ of each dataset would be obtained individually, and we can also assess the uncertainty for each parameter. The total $\chi^{2}_{\nu}=1.3$. 

All datasets show a low valley of $\chi^{2}_{\nu}$ around $k \sim 3$ over a broad range of $n$ and one can readily rule out any material with $k \leq 1$. We can see that it is the polarization that provides the strongest constraint. 
Comparing $Z_{11}^{*}$ (Fig.~\ref{fig:nk_2d}a, b, c) against $N_{12}$ (Fig.~\ref{fig:nk_2d}d), one can see that a change in $k$ only results in a shallow change to $\chi^{2}_{\nu}$ in the $Z_{11}^{*}$, while the same change in $k$ modifies $\chi^{2}_{\nu}$ drastically for polarization (i.e., narrower valley along $k$). 

As expected based on Sec.~\ref{sec:methods}, $n$ does not impact $Z_{11}^{*}$ or $N_{12}$ significantly, which gives a poor constraint on $n$, as evident in $\chi^{2}_{\nu}$. This is deceiving to a certain degree, since $k$ spans orders of magnitude, while $n$ only covers a factor of a few. The underlying reason is that real materials span many orders of magnitude in $k$ and only a small range in $n$. 
For example, water ice with $m\sim 1.3 + 10^{-6}i$ \citep{Warren2008JGRD..11314220W} and amorphous carbon with $m \sim 2.3+0.7i$ \citep{Zubko1996MNRAS.282.1321Z} are different materials and $k$ changes by orders of magnitude, but $n$ only differs a little. 
The uncertainty of $n$ assessed from MCMC mostly originates from polarization (Fig.~\ref{fig:nk_2d}d). 

\subsection{Composition} \label{sec:fitting_composition}

\begin{table}
    \centering
    \begin{tabular}{l c c l}
    Species & $n$ & $k$ & Ref. \\
    \hline
	Water ice                        & 1.30 & 1.62e-6  & (1)              \\
	Water ice                        & 1.32 & 2.821e-6 & (2)                 \\
	Water ice                        & 1.31 & 1.145e-6 & (3)              \\
	Astronomical Silicate            & 1.69 & 3.077e-2   & (4)        \\
	Amorph. Olivine                & 1.58 & 3.107e-2   & (5) \\
	Amorph. Olivine (iron poor)    & 1.66 & 5.412e-4 & (3)              \\
	Amorph. Olivine (normal)       & 1.75 & 2.543e-2   & (3)              \\
	Amorph. Olivine (iron rich)    & 1.75 & 4.705e-2   & (3)              \\
	Cryst. Olivine              & 1.68 & 3.029e-2   & (6)  \\
	Amorph. Pyroxene (Mg0.4)       & 1.68 & 1.75e-2    & (7)            \\
	Amorph. Pyroxene (Mg1.0)       & 1.56 & 3.7e-5   & (7)            \\
	Cryst. Pyroxene (iron poor) & 1.59 & 3.7e-5   & (3)              \\
	Cryst. Pyroxene (normal)    & 1.63 & 2.689e-3  & (3)              \\
	Cryst. Pyroxene (iron rich) & 1.70 & 6.5e-3    & (3)              \\
	Organics                         & 1.63 & 1.247e-2   & (3)              \\
	Organic Refractories             & 2.04 & 0.2097    & (2) \\
	Tholins                          & 1.65 & 1.096e-3  & (8)  \\
    Amorph. Carbon                 & 2.34 & 0.7212    & (9) \\
	Iron                             & 3.36 & 4.144     & (3)              \\
	Troilite                         & 6.05 & 2.168     & (3)              \\
    \hline
    \end{tabular}
    \caption{
        A table of $n+ik$ for various species at $\lambda=1$~$\mu$m. References: (1) \cite{Warren2008JGRD..11314220W}, (2) \cite{Li1997A&A...323..566L}, (3) \cite{Henning1996A&A...311..291H}, (4) \cite{Draine2003ARA&A..41..241D}, (5) \cite{Li1997A&A...323..566L}, (6) \cite{Li2001ApJ...550L.213L}, (7) \cite{Dorschner1995A&A...300..503D}, (8) \cite{Khare1984Icar...60..127K}, (9) \cite{Zubko1996MNRAS.282.1321Z}. 
        A single species can have different measurements. In Sec~\ref{sec:fitting_composition}, we adopt the following representative $m$ for each species:
        water ice with $m=1.3+2 \times 10^{-6}i$, silicates with $m=1.6 + 3 \times 10^{-3} i$, organics with $m=1.6 + 10^{-2} i$, carbon with $m=2.3 + 0.7 i$, troilite with $m=6.05 +2.17 i$, and iron with $m=3.3 + 4.2 i$.
    }
    \label{tab:material_nk}
\end{table}

What types of grains can provide the large $k$ in the optical? We list in Table~\ref{tab:material_nk} the $m$ at $\lambda=1$~$\mu$m of several materials based on solar system objects, including water ice, various silicates, organics, carbon, and iron species \citep{Pollack1994ApJ...421..615P, Kearsley2007AdSpR..39..590K, Protopapa2014Icar..238..191P}. Water ice has very low $k \sim 10^{-6}$, while the silicates have $k \sim 10^{-2}$ depending on the iron content where high iron content leads to higher $k$. Carbon and organics also do not have $k$ above 1 with the highest one being amorphous carbon at $k=0.72$ \citep{Zubko1996MNRAS.282.1321Z}. Clearly, the only species with $k$ near $3$ are iron and troilite. 

Building upon the assumption of a homogeneous dust population, we can further assume that each grain is individually heterogeneous and its refractive index is related to the refractive index of the constituents through the Bruggeman mixing rule \citep{Videen2015JQSRT.150...68V}. 
With the various adopted refractive index, we can estimate the necessary volume fraction of the constituents in order to produce the measured $n$ and $k$. The Bruggeman mixing rule is 
\begin{align} \label{eq:Bruggeman_mixing}
    \sum_{i} f_{i} \frac{\epsilon_{i} - \bar{\epsilon}}{\epsilon_{i} + 2 \bar{\epsilon}} = 0
\end{align}
where $\epsilon$ is the dielectric constant related to $m$ through $\epsilon = m^{2}$. $\epsilon_{i}$ refers to the dielectric constant of the $i$th constituent, while $\bar{\epsilon}$ is the measured effective medium that is related to the best-fit $n$ and $k$. $f_{i}$ is the volume fraction of the $i$th constituent that satisfies
\begin{align} \label{eq:volume_fraction_unity}
    \sum_{i} f_{i} = 1
\end{align}
and is the quantity we wish to solve. 
Eq.~\ref{eq:Bruggeman_mixing} and Eq.~\ref{eq:volume_fraction_unity} amount to three constraints. However, there exist many possible compositions even for a small number of constituent materials, so the problem is underconstratined. As such, we consider a Monte Carlo approach and assess what combinations of volume fractions are possible. 

We consider the following materials with their adopted representative $m$ based on Table~\ref{tab:material_nk}: water ice, silicates, organics, carbon, troilite, and iron. We sample $f_{i}$ from a Dirichlet distribution, which satisfies Eq.~\ref{eq:volume_fraction_unity}. For $\bar{\epsilon}$, we uniformly sample $n$ and $k$ within $\pm 3\sigma$ of their best-fit values. The sampled values can be used to assess the left-hand side of Eq.~\ref{eq:Bruggeman_mixing} and we accept solutions whose absolute difference from 0 is within $0.03$.

\begin{figure*}
    \centering
    \includegraphics[width=\textwidth]{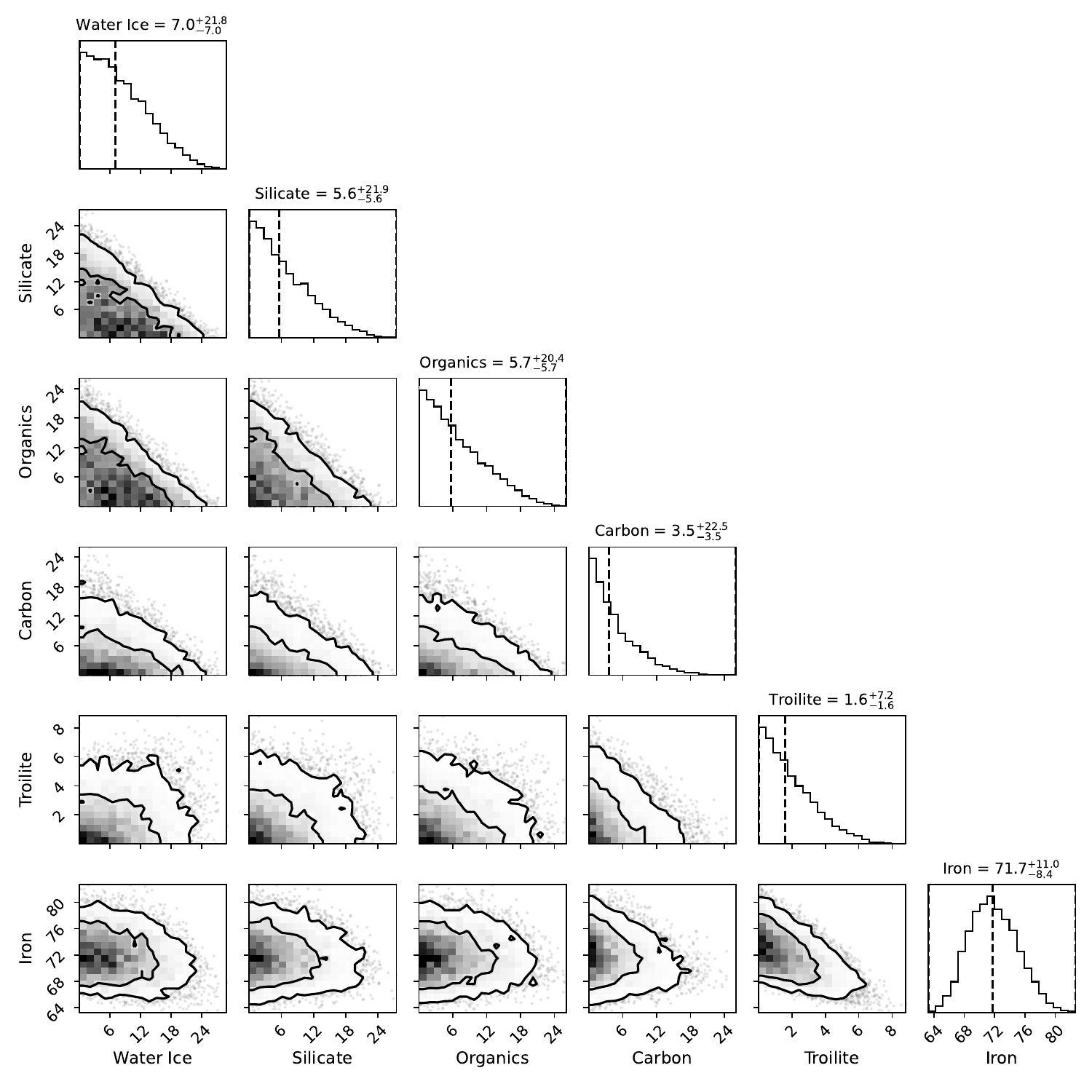}
    \caption{
        The corner plot showing the distribution of accepted volume fractions (in units of percent) following the Bruggeman mixing rule solved for each composition. The diagonal shows the marginalized distribution and the titles show its median, while the range shows the minimum and maximum values accepted. }
    \label{fig:mc_mixing}
\end{figure*}

Fig.~\ref{fig:mc_mixing} shows the distribution of acceptable $f_{i}$ as a corner plot. Clearly, iron is the most favored material requiring $\sim 70\%$ in volume fraction. Judging simply from representative values, grains can only allow $\sim 5\%$ volume fractions of water ice, silicates, organics, carbon, or troilite, although the individual upper limits can be as high as $\sim 20\%$ for some materials and reach $\sim 30\%$ if combined. Except for iron, all materials are skewed to a lower limit of 0, meaning there are several solutions that do not require that material. In contrast, iron has a large lower limit $(\sim 60\%)$, because no other material can provide a $k$ greater than the best-fit value of $3.3$. 

\subsection{Flux Density Modeling} \label{sec:HR4796_flux_density_modeling}

We have shown that the Stokes~$I$ phase function and polarization fraction require high $k$ material and confidently rules out low $k$ material. It remains unclear what type of material can satisfy the measured $n$ and $k$ at $\lambda \sim 1$~$\mu$m, but the current candidate appears to be iron, or at least materials with large volume fractions of iron. Assuming the grains are indeed pure iron, which provides a constrained set of $n+ik$ as a function of $\lambda$ \citep{Henning1996A&A...311..291H}, we can predict the expected flux density $F_{\nu}$ across wavelength from $\lambda=1$~$\mu$m to 1~mm. First, adopting the laboratory measured $n+ik$, we ask if iron can reproduce the red slope of the spectrum of scattered light near $\lambda \sim 1$~$\mu$m \citep{Debes2008ApJ...673L.191D}. Second, we calculated the expected thermal emission at longer wavelengths and demonstrate that the iron has a drastically different behavior compared to silicates or carbon.

For the scattered-light images of the disk, we use data from HST NICMOS \citep{Debes2008ApJ...673L.191D} and Magellan with adaptive optics \citep{Rodigas2015ApJ...798...96R}. For Eq.~\ref{eq:Fnu_s}, we integrate along $\Phi$ between $\pm 20^{\circ}$ of the ansae, which corresponds to the aperture used to obtain the scattered-light data. 
The flux density that covers the wide thermal-emission distribution follows from Table~2 of \cite{Rodigas2015ApJ...798...96R}, which includes data from \cite{Chen2014ApJS..211...25C, Wahhaj2005ApJ...618..385W, FajardoAcosta1998AJ....115.2101F, Telesco2000ApJ...530..329T, Koerner1998ApJ...503L..83K, Moerchen2011A&A...526A..34M, Jura1998ApJ...505..897J, Jura1993ApJ...418L..37J, Jura1995ApJ...445..451J, Low2005ApJ...631.1170L, Yamamura2010yCat.2298....0Y, Riviere2013A&A...555A..67R, Greaves2000Icar..143..155G, Sheret2004MNRAS.348.1282S, Nilsson2010A&A...518A..40N}.

Much of the geometry of the disk has already been constrained \citep[e.g.][]{Chen2020ApJ...898...55C, Kueny2026ApJ..1001..189K}. We adopt $h=0.01$, $R_{c}=76.8$~au, $\alpha_{\text{in}}=45$, and $\alpha_{\text{out}}=-15$. For the grain size distribution, we set $\rmin=9.1$~$\mu$m as measured from the phase functions (Sec.~\ref{sec:application}). The maximum grain size does not matter much as long as $\rmax$ is much larger than $2\pi \lambda$. We set $\rmax=1$~mm. 
The only free parameters left are $n_{c}$ and $T$. 
Instead of fitting the data with precision for this section, we simply aim to obtain the correct order of magnitude, which is enough to elucidate the problem. We assume $T=100$~K, which is determined predominantly by the location of the peak of the thermal part of the spectrum \citep[e.g.][]{Jura1998ApJ...505..897J}. We set $n_{c}=1.1 \times 10^{-7}$~cm$^{-4}$ with $r_{c}=10$~$\mu$m for the iron model to fit the scattered light data. For comparison, we also show the corresponding astrosilicate and amorphous carbon models with the same values.

\begin{figure*}
    \centering
    \includegraphics[width=\textwidth]{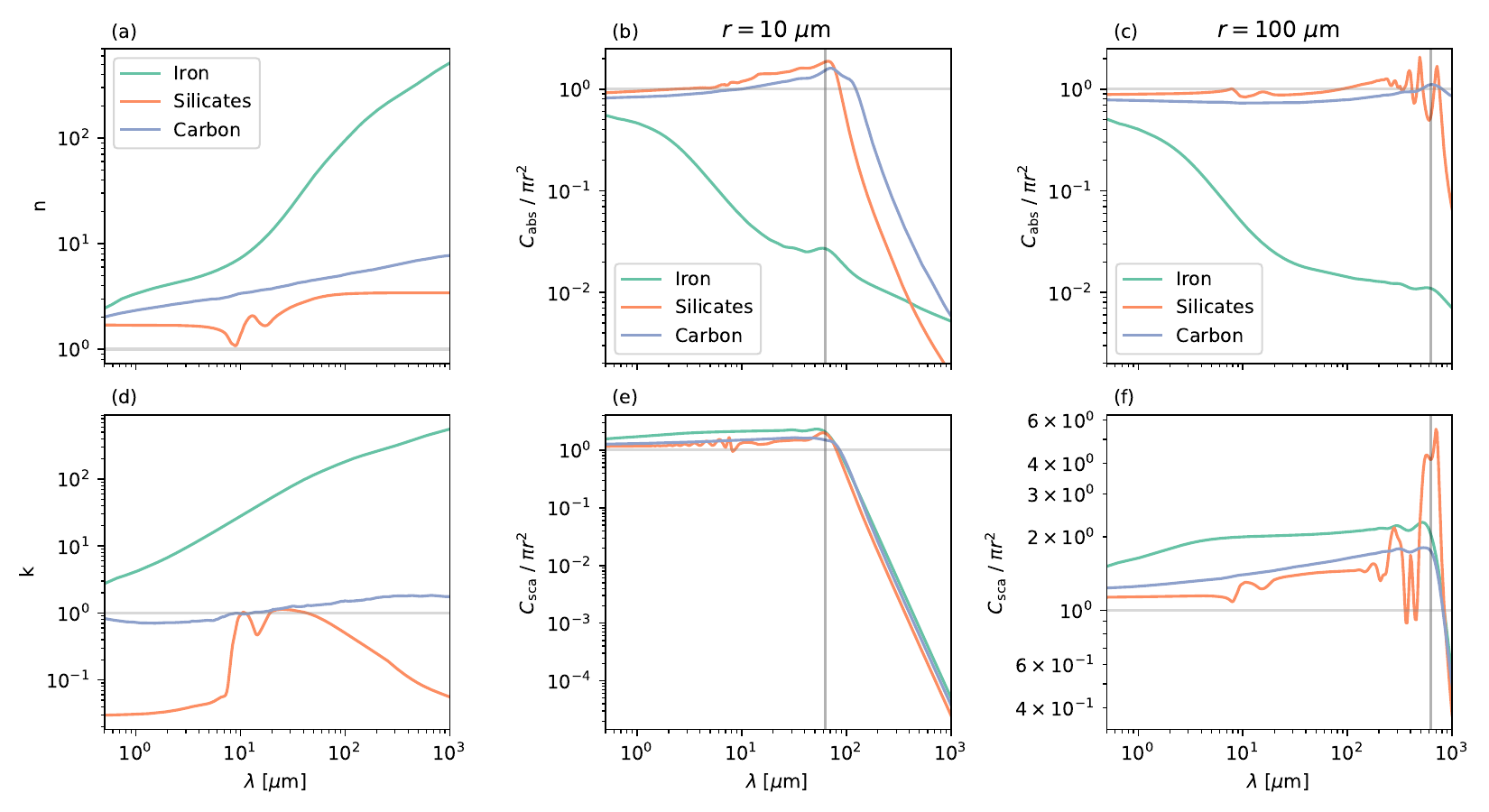}
    \caption{
        Comparisons of $n+ik$ as a function of $\lambda$ and its impact on $\Cabs$ and $\Csca$. Panels a and b show $n$ and $k$ for astrosilicates \citep{Draine2003ARA&A..41..241D}, amorphous carbon \citep{Zubko2009JQSRT.110.1741Z}, and iron \citep{Henning1996A&A...311..291H}. The horizontal gray line corresponds to $n=1$ and $k=1$. Panels b and e show the corresponding $\Cabs$ and $\Csca$ calculated from Lorenz-Mie theory for a spherical grain with radius $10$~$\mu$m. Panels c and f show the same plots but for a $100$~$\mu$m sphere. The vertical lines mark where $2 \pi r /\lambda = 1$. The drastically large $n$ and $k$ at longer $\lambda$ of iron severely diminishes its $\Cabs$. 
    }
    \label{fig:nk_mie_q}
\end{figure*}

There is one technical challenge that prevents a fully consistent comparison between scattered light and thermal emission. The refractive index of iron is drastically different from those of silicates or carbon. Fig.~\ref{fig:nk_mie_q}a and d show the $n$ and $k$ across a wide range in $\lambda$ for the astrosilicates \citep{Draine2003ARA&A..41..241D}, amorphous carbon \citep{Zubko2009JQSRT.110.1741Z}, and iron \citep{Henning1996A&A...311..291H}. Table~\ref{tab:material_nk} shows that at $\lambda=1$~$\mu$m, these have large differences in $k$, while $n$ are relatively comparable. However, at longer wavelengths, like $\lambda=100$~$\mu$m, both $n$ and $k$ of iron increase dramatically to $n > 100$ and $k>100$. In contrast, the silicates and carbon have $n \sim 3$ and $\sim 6$, while $k \sim 0.1$ and $\sim 1$, respectively. While each are individually different, iron is in a completely different regime, and this strongly impacts $\Cabs$ and $\Csca$. In this regime, \texttt{glitterin} completely breaks down by being drastically outside its training space \citep{Lin2025PASP..137l4502L}. Thus, we are forced to use Lorenz-Mie theory.

Fig.~\ref{fig:nk_mie_q}b and e show the $\Cabs$ and $\Csca$ of a 10~$\mu$m sphere normalized by $\pi r^{2}$. Note that $\renc=\rpja=\rvol$ for spheres. While $\Cabs$ for silicates and carbon are comparable across wavelength, $\Cabs$ for iron is easily an order of magnitude less. At the same time, $\Csca$ between all three species are relatively comparable. This qualitative difference remains true for the larger grains that dominate the emission at longer wavelengths. For example, like $r=100$~$\mu$m, as shown in Fig.~\ref{fig:nk_mie_q}c and f, $\Cabs$ of iron is $\sim 2$ orders of magnitude less efficient at emitting than silicates or carbon.

\begin{figure*}
    \centering
    \includegraphics[width=\textwidth]{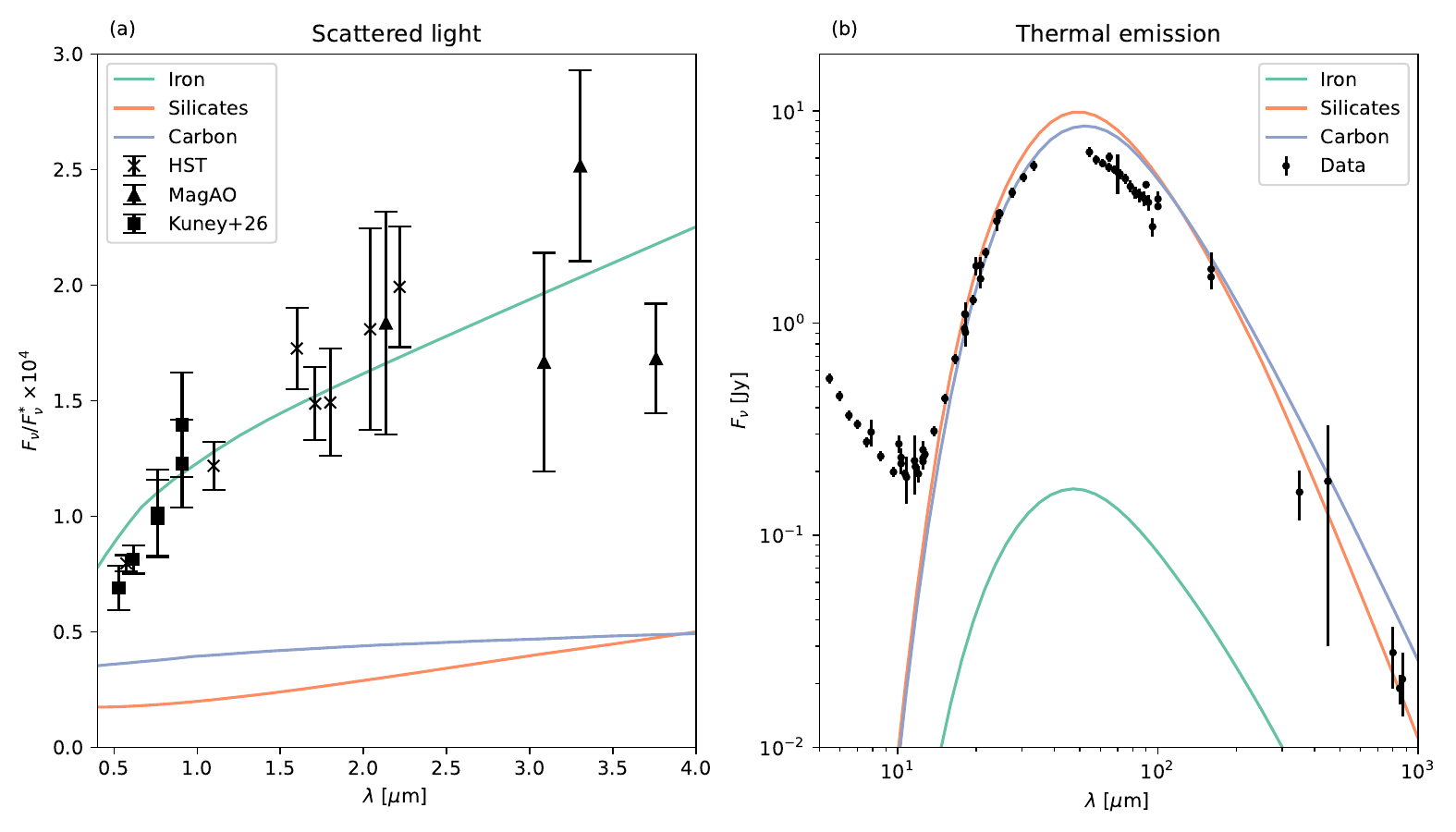}
    \caption{The scattered light and thermal emission of difference species. Panel a: The scattered light normalized by the stellar light, $F_{\nu}^{(s)} / F_{\nu}^{*}$, from $\lambda=0.5$ to 4~$\mu$m. The data are from HST \citep{Debes2008ApJ...673L.191D} and from the Magellan with adaptive optics \citep{Rodigas2015ApJ...798...96R}. Panel b: the flux density from $5$~$\mu$m to $1$~mm, which is predominantly thermal emission of the disk. The sharp decrease from $5$ to 10 ~$\mu$m corresponds to flux from the star. Each panel shows the expected flux density from astrosilicates (orange; \citealt{Draine2003ARA&A..41..241D}), amorphous carbon (blue; \citealt{Zubko2009JQSRT.110.1741Z}), and iron (green; \citealt{Henning1996A&A...311..291H}). 
    }
    \label{fig:sed_composite}
\end{figure*}

The drastic difference in $n$ and $k$ makes a clear imprint in the flux density across the spectrum. 
Fig.~\ref{fig:sed_composite}a shows the scattered light normalized by the stellar flux, $F^{(s)}_{\nu} / F_{\nu}^{*}$ in the optical wavelengths. We adopt the same $n_{c}$ for silicates and carbon. 
Clearly, if each iron particle were replaced by silicate or carbon, the scattered light of the disk would decrease. 
Furthermore, since $Z_{11}^{*}$ and $N_{12}$ from Sec.~\ref{sec:application} have already ruled out silicates and carbon as material for the smallest grains, the values here represents their upper limit even if there exists grains as small as $\renc=9.1$~$\mu$m.

Fig.~\ref{fig:sed_composite}a also shows that the case of pure iron is able to reproduce the red slope. We note that this is not a unique solution within this wavelength range as other possibilities, like tholins, exist \citep{Debes2008ApJ...673L.191D}. Nevertheless, at least the red slope does not immediately rule out pure iron.

Fig.~\ref{fig:sed_composite}b shows the thermal emission for each case for the same $n_{c}$. Clearly, thermal emission from iron does not match the observed data even with $\rmax=1$~mm grains. Strikingly, iron emits $\sim 100$ times less than the silicates or carbon, as discussed with Fig.~\ref{fig:nk_mie_q}. Silicates and carbon happen to be at the correct order of magnitude of the observed thermal emission even though their scattered light is less than that of iron (Fig.~\ref{fig:sed_composite}a). In order to match iron to the thermal emission, we would need to increase $n_{c}$ by 100, but that would overproduce the scattered light. Conversely, in order to fit silicates or carbon in the scattered light, we would need to increase $n_{c}$ by at least a factor of $\sim 5$, but that would emit much more thermal emission than the data would allow. This is exactly the conundrum identified by \cite{Rodigas2015ApJ...798...96R}.

\section{Discussion} \label{sec:discussion}

\subsection{Resolving the tension between scattered light and thermal emission} \label{sec:resolving_flux_density_tension}

Sec.~\ref{sec:application} showed that the scattering phase function and polarization fraction of HR~4796A requires grains with high $k$. Recently, \cite{Bonduelle2026A&A...714A.497B} observed HR~4796A with SPHERE/ZIMPOL ($\lambda=$0.63 and 0.79~$\mu$m) and SPHERE/IRDIS ($\lambda=1.25$~$\mu$m) and inferred $Z_{11}^{*}$ by fitting double Henyey-Greenstein functions and $N_{12}$ by fitting the so-called beta function \citep{Ren2023A&A...680A.114R}. They showed that the experimentally measured $N_{12}$ of iron sulfide (troilite and pyrrhotite) could produce the observed $\sim 50\%$ polarization. Intriguingly, since troilite has $m \sim 6.1 + 2.2 i$ (Table~\ref{tab:material_nk}), the proposed material goes in the same direction as our inferred requirement of high $k$, making it an independent result through experimental means. Future efforts to experimentally analyze iron particles or apply \texttt{glitterin} to the new multiwavelength observations will be valuable in testing the candidate materials. 

Beyond fitting the phase functions, simultaneously fitting the scattered light and thermal emission of the disk of HR~4796A, which covers several orders of magnitude in wavelength, has been shown to be difficult. \cite{Rodigas2015ApJ...798...96R} used Lorenz-Mie theory and assumed a single grain population that can be a mixture of various root compositions. When fitting for the scattered light alone, they found solutions that generally favored silicates (olivine and pyroxene, although with large degeneracies), but these solutions over-estimated the thermal emission. When fitting for the thermal emission alone, they found solutions that favored amorphous carbon or the astrosilicates, but these underestimated the scattered light.

From this exploration, the origin of the spectrum problem of HR~4796A is that the ring of dust is not a single, homogeneous population. We propose that two distinct populations with one being iron (or some material dominated by iron) is one solution. Collisions of differentiated bodies with an iron core and silicate mantle would naturally produce two distinct populations. It is, however, intriguing why HR~4796A only has upper limits of CO gas \citep{Kennedy2018MNRAS.475.4924K}. If the disk requires collisions in order to explain the presence of iron, the ice content of planetesimals could be low. 

Calculations of dust aggregates with $m$ representative of silicates \citep{Penttila2021JQSRT.26207524P} show that very large particles  ($x \gtrsim 1000$) could also qualitatively produce the odd phase function and the forward-peaked polarization fraction. Laboratory measurements of large compact particles confirm this \citep{Munoz2020ApJS..247...19M}. However, given a size distribution that has many more small particles than large ones, these large grains cannot compete with grains whose size parameters are nearest to $1 \sim 10$ at moderate scattering angles (Sec.~\ref{sec:effects_of_size_distribution}), or for the case of HR~4796, $\xenc \sim 75$ (Sec.~\ref{sec:HR4796_fitting_results}). 
Large grains could only dominate the phase function if the smaller grains were removed, but these large grains would produce even less scattered light and could not simultaneously match the thermal emission and scattered light (Sec.~\ref{sec:HR4796_flux_density_modeling}).

The caveat in this exploration of the spectrum is the use of Lorenz-Mie theory for assessing the thermal emission. While $Z_{11}$ and polarization of irregularly shaped grains are very different compared to that of spheres, it is unclear how different or similar $\Cabs$ would be when comparing a spherical versus an irregularly shaped iron particle. For materials with low to intermediate $k$, the two types only differ by a factor of a few \citep{Lodge2024MNRAS.535.1964L,  Lin2025PASP..137l4502L}. Simulations with DDA for large grains with $n \sim 100$ and $k\sim100$ and beyond are technically challenging.

A fundamental assumption is that the grain simulations, which \texttt{glitterin} was trained on, can approximate the scattering behavior of iron particles. Several works have shown that the adopted particle shape can successfully approximate laboratory-measured scattering matrix, including feldspar \citep{Zubko2013JQSRT.131..175Z}, olivine \citep{Videen2018JQSRT.211..123V}, forsterite \citep{Zubko2024JQSRT.32309053Z}, and hematite \citep{Lin2025PASP..137l4502L}. These examples demonstrate that scattering simulations of irregularly shaped grains likely capture the main physics of scattering of realistic particles and its dependence on composition that spherical grains cannot. Additional laboratory measured scattering matrix of iron particles will be helpful.

\subsection{Can iron survive the radiation pressure?} \label{sec:beta_max}

In this section, we assess if iron can be ruled out because radiation pressure is one mechanism to remove dust grains. 
The gravitational force from a star for a grain of radius $R$ is
\begin{align} \label{eq:Fgrav}
    F_{\text{grav}} = \frac{ G M_{*} m_{\bullet} }{ R^{2} },
\end{align}
where $M_{*}$ is the stellar mass and $m$ is the mass of the grain. The mass of an irregularly shaped grain can be related to $\rvol$ by definition through
\begin{align}
    m_{\bullet} = \frac{4\pi}{3} \rho_{s} \rvol^{3}
\end{align}
where $\rho_{s}$ is the specific weight. 

The outward force due to radiation pressure from a blackbody star for a grain of radius $R$ is 
\begin{align} \label{eq:Frad}
    F_{\text{rad}} = \frac{\pi}{c} \bigg( \frac{R_{*}}{R} \bigg)^{2} \int B_{\nu}(T_{*}) \bigg[ 
        \Cext
        - 2 \pi \int Z_{11}(\mu) \mu d\mu
    \bigg]
    d\nu
\end{align}
where $c$ is the speed of light, $R_{*}$ is the radius of the star, $T_{*}$ is the temperature of the star, and $\mu \equiv \cos \theta$ for convenience.
The meaning of Eq.~\ref{eq:Frad} is clear: the amount of force on the grain comes from all the radiation that the grain can intercept (determined by the extinction cross-section) offset by the change in momentum carried away by scattered radiation parallel to the initial radiation direction (determined by $Z_{11}$).\footnote{Note that Eq.~\ref{eq:Frad} uses the ensemble-averaged quantities $\Cext$ and $Z_{11}$, which are only meaningful for the intensity that an observer sees. The radiation pressure on an irregularly shaped grain depends on the $\Cext$ and $Z_{11}$ unique to each grain, which can differ from the ensemble average. Since we do not know about the individual cross-sectional quantities for each unique grain, we are limited to using the ensemble average, meaning our implicit assumption when using Eq.~\ref{eq:Frad} is that the ensemble-averaged quantities are representative of the individual grains.} 

The quantity in square bracketts in Eq.~\ref{eq:Frad} is the cross-section of radiation pressure $C_{\text{pr}}$ and can be reorganized into the widely adopted form \citep[e.g.][]{Burns1979Icar...40....1B}:
\begin{align}
    C_{\text{pr}} &= \Cabs + \Csca (1 - g_{a}) \\
    g_{a} &\equiv \frac{ \int Z_{11} \mu d\mu }{\int Z_{11} d\mu } \nonumber
\end{align}
where $g_{a}$ is the usual scattering asymmetry parameter. However, for our purposes below, Eq.~\ref{eq:Frad} is more useful and physically intuitive.

The ratio between $F_{\text{rad}}$ and $F_{\text{grav}}$ is often defined as 
\begin{align}
    \beta \equiv \frac{F_{\text{rad}}}{F_{\text{grav}}}
\end{align}
and controls the dynamical behavior. 
Radiation pressure provides the outwards force that counteracts the inward graviational force.
A grain can only exist on a stable orbit if $\beta < 0.5$.

Generally, $F_{\text{rad}}$ requires integrating over all frequency, taking into account that $\Cext$ and $Z_{11}$ are both frequency dependent due to the size parameter (Eq.~\ref{eq:size_parameter}) and also due to the frequency dependent $m$ for a given composition \citep[e.g.][]{Arnold2019AJ....157..157A}. 
Instead of assuming various compositions, we adopt an agnostic approach and demonstrate that we can place an upper limit on $\beta$ by making two simplifying assumptions. First, since large grains generally forward scatter, $F_{\text{rad}}$ has a strict upper limit that is 
\begin{align} \label{eq:F_rad_upper_limit}
    F_{\text{rad}} <  \frac{\pi}{c} \bigg( \frac{R_{*}}{R} \bigg)^{2} \int B_{\nu}(T_{*}) \Cext d\nu
\end{align}
simply because we have ignored the momentum carried away by the scattered radiation. Second, for HR~4796A, since $T_{*}\sim 9500$~K \citep{Gerbaldi1999A&AS..137..273G, Saffe2008A&A...490..297S, Rodigas2015ApJ...798...96R, Marino2026A&A...705A.195M}, the photons that provide most of the radiation have $\lambda \sim 0.3$~$\mu$m, which is much smaller than our inferred $9.1$~$\mu$m minimum grains ($\xenc \sim 190$). In other words, for the vast majority of photons, the grains are near the geometrical limit. From the extinction paradox, $\Cext$ becomes a fixed value in this limit that is two times the projected area, $2 \pi \rpja^{2}$ (Eq.~\ref{eq:rpja_g_renc}), regardless of $m$. 
We can thus simplify the integration over frequency by 
\begin{align} \label{eq:Bnu_with_rpja}
    \int B_{\nu}(T_{*}) \Cext d\nu \sim \frac{\sigma_{\text{sb}}}{\pi} T^{4} \times 2 \pi \rpja^{2}
\end{align}
where $\sigma_{\text{sb}}$ is the Stefan-Boltzmann constant.
For radiation with wavelengths much larger than $\renc$ (e.g., dipole limit), $\Cext$ drops below $2 \pi \rpja^{2}$, making the above expression approximately an upper limit, but with complications for radiation with wavelengths comparable to $\renc$.

Thus, from Eq.~\ref{eq:F_rad_upper_limit} and \ref{eq:Bnu_with_rpja}, $\beta$ also has an upper limit and the value is approximately: 
\begin{align}
    \beta < \frac{3}{8 \pi} \frac{L_{*}}{G M_{*} c \rho_{s} } \frac{\rpja^{2}}{\rvol^{3}}.
\end{align}
This constraint is relatively free of uncertainty from the wavelength-dependent $m$. 
The structural details of irregularly shaped grains is encapsulated in the relation between $\rpja$ and $\rvol$. The ratio $\rpja^{2} / \rvol^{3}$ is approximately the surface-to-volume ratio of a grain.
For Agglomerated Debris Particles, we know that $\rpja / \rvol \sim 1.26$ \citep{Zubko2024JQSRT.32309053Z}. 

We adopt the values for HR~4796A with $L_{*}=23 L_{\odot}$ \citep{Gerbaldi1999A&AS..137..273G, Rodigas2015ApJ...798...96R, Lawson2024ApJ...967L...8L} and $M_{*}=2.18 M_{\odot}$ \citep{Gerbaldi1999A&AS..137..273G, Marino2026A&A...705A.195M}. The measured minimum $\renc$ corresponds to $\rvol=5.6$~$\mu$m for the considered particles. We adopt $\rho_{s}=7.87$~g cm$^{-3}$ which is the specific weight for iron \citep{Pollack1994ApJ...421..615P} and find that
\begin{align}
    \beta < 0.44 \bigg( \frac{L_{*}}{23 L_{\odot}} \bigg)
    \bigg( \frac{2.18 M_{\odot}}{M_{*}} \bigg)
    \bigg( \frac{7.87 \text{g cm}^{-3}}{ \rho_{s}} \bigg)
    \bigg( \frac{5.6~\mu\text{m}}{\rvol} \bigg)
\end{align}
The most poorly constrained quantity is $\rho_{s}$, since we do not know the composition. Nevertheless, by applying $\rho_{s}$ for iron, we can see that pure iron grains are on stable orbits. This is generally true for any material with high $\rho_{s}$ as the higher $\rho_{s}$ makes it less susceptible to removal for the same $F_{\text{rad}}$.
For smaller $\rho_{s}$ cases, like $\rho_{s}=3$~g cm$^{-3}$ representative of silicates, we get $\beta < 1.16$, which is not a useful constraint. The value of $\rho_{s}$ can be as low as $\rho_{s} \sim 7.0$~g~cm$^{-3}$ to still have $\beta<0.5$, meaning radiation pressure cannot remove any grain with $\rho_{s} > 7.0$~g~cm$^{-3}$. Similarly, the iron particles can be as small as $\rvol = 5.0$~$\mu$m ($\renc=8.2$~$\mu$m) and still maintain $\beta<0.5$.

We suspect that there should be a compositional gradient in debris disks arising from the differences in the specific weight due to $\beta \propto 1 / \rho_{s}$. Lighter particles are more likely to be blown out, while heavier particles can stay on stable orbits. This effect could be offset or strengthened by dependencies on the refractive index and the stellar spectrum \citep[e.g.][]{Arnold2019AJ....157..157A}. 
To the best of our knowledge, we do not know of any dynamical simulation that incorporates the effect of differences in the specific weight, but such a simulation would be very informative. 

\subsection{On the Origin of the Universal Phase Function}

As mentioned in Sec.~\ref{sec:introduction}, there appears to be a universal phase function that monotonically decreases from forward scattering to backscattering. From Sec.~\ref{sec:methods}, we now understand that the monotonic decrease could come from two effects. First, as long as there is a size distribution, covering grains smaller than the observing wavelength up to grains larger than the observing wavelength, the increasing level of forward scattering with increasing grain sizes automatically gives a forward scattering peak for the population (the size filtering effect). 
Several works have already demonstrated this effect even with spherical grains, which is not surprising, since forward scattering is relatively insensitive to the grain shape or refractive index. Second, low $k$ material (approximately $k \lesssim 0.1$) more readily exhibits the monotonic decrease regardless of size distribution. The ubiquity of water ice and silicates in various astronomical environments (debris disks, comets, Saturn's rings) helps maintain the monotonic decrease. 

From another perspective, in order to obtain a phase function that does \textit{not} follow the universal phase function, there needs to be a lack of grains smaller than or comparable to the wavelength \textit{and} a lack of low $k$ material. The stringent conditions for this alternative is the origin of universality.

Compared to other astronomical settings that show the universal phase function, we expect that debris disks around A-type stars likely foster favorable conditions to observe the iron phase functions from two aspects. First, planetesimals larger than a few tens of kilometers could undergo differentiation and form an iron core and silicate mantle \citep{Hevey2006M&PS...41...95H}. Collisions between planetesimals expected in debris disks can release the two distinct populations of silicates and iron particles (which explains both the scattered light and thermal emission; Sec.~\ref{sec:resolving_flux_density_tension}). Second, the immense radiation pressure from these stars can blow out the smaller particles with a preference to remove the lighter silicate grains. The net result is that the smallest grains are more likely iron particles (Sec.~\ref{sec:beta_max}). Since the minimum grain sizes are $\sim 10$~$\mu$m, the scattered light at $\lambda \sim 1$~$\mu$m is sensitive to the refractive index of these smallest grains (Sec.~\ref{sec:methods}), which should correspond to iron in this case.

Resolving $Z_{11}$ and $N_{12}$ of A-type stars compared to those of late-type stars is a natural way to test the hypothesis. We expect that since radiation pressure from late-type stars cannot remove the small grains, debris disks around these stars should show phase functions with a monotonic decrease. How frequently we detect the high~$k$ phase functions amongst early-type stars probably tracks how frequently differentiated bodies are destroyed and release iron. 
Furthermore, since multiple collision events continuously supply small particles, we expect that the concentration of iron particles should continuously increase as the small silicates are removed more easily than iron. Naively, older systems around A-type stars could have more small, iron particles accumulated over time.






\section{Conclusion} \label{sec:conclusion}
Scattering of irregular grains avoids the severe resonance that exists with spherical grains which impacts the scattering phase function, the polarization, and how to properly infer the properties of grains. For the first time, we systematically analyze the impacts of the complex refractive index $m=n+ik$ and the grain size parameter $\xenc$ (Eq.~\ref{eq:size_parameter}) on the resulting light-scattering properties of irregularly shaped grains using \texttt{glitterin}. Our main conclusions are as follows: 
\begin{enumerate}
    \item The normalized scattering phase function $Z_{11}^{*}$ and polarization fraction $N_{12}$ are independent of $m$ when grains have small size parameters. Both quantities differ only when grains are relatively large, i.e., when $\xenc \equiv 2\pi \renc/\lambda \gtrsim 1$. The gentle backscattering slope of $Z_{11}^{*}$ and its $50\%$, fowardly peaked $N_{12}$, like that observed from HR~4796A, only occurs for large $\xenc \gtrsim 10$ and when $k \gtrsim 1$. 
    \item For a typical size distribution that follows $n_{d}(r) \propto r^{-3.5}$, forward scattering angles $\theta$ are dominated by the largest grains, intermediate $\theta$ are dominated by the intermediate $\xenc \sim 20$ grains, and backscattering $\theta$ are dominated by $\xenc \sim 1$ grains. This size filtering effect is due to the different $\renc$-dependence of $Z_{11}$. 
    \item  We consider HR~4796A at $i'$-band (762~nm), $z'$-band (909~nm), and $K_{1}$-band (2.05~$\mu$m) and estimate the best-fit and uncertanties through \texttt{emcee}. We show that a single dust population of $n=2.2\pm 0.2$, $k=3.30\pm0.07$, and a minimum grain size $\renc=9.1\pm0.5$~$\mu$m can simultaneously reproduce the scattering phase function and its polarization, which was difficult to achieve with spherical particles. 
    \item By assuming a Bruggeman mixing rule and solving for the volume fraction of various dust composition, we find that the measured $m$ is best explained by large fractions of iron whose $m\sim3.4+4.1i$ at $\lambda=1$~$\mu$m. We adopt semi-analytical disk models for the scattered light and thermal emission and compare against the literature. We find that pure iron particles can explain the red slope in the near IR. However, iron particles emit poorly and cannot explain the observed thermal emission on its own. From order-of-magnitude estimates, we propose that the disk requires two distinct dust populations, one of iron and another potentially of silicates, to explain the scattered light and thermal emission. 
    \item To assess if the inferred particles can survive the radiation pressure, we derived an upper limit to the ratio of the radiation-pressure force and the gravitational force, $\beta$. By ignoring scattered light and utilizing the extinction paradox, the upper limit is relatively insensitive to the detailed $m$ of a material. For iron with the inferred $\renc$, the upper limit is $\beta<0.5$, largely benefitted by the large specific weight. 
    \item The existence of iron particles could also explain why HR~4796A does not follow the universal phase function seen in other debris disks around late-type stars or dust in the Solar System \citep{Hughes2018ARA&A..56..541H}. The universal phase function can be produced by low-$k$ material, such as water ice or silicates, or with a size distribution that extends down to $\xenc < 1$. The immense radiation around an A-type star is a relatively unique environment that systematically blows out small, lightweight particles, making it possible to observe a phase function different from the universal phase function. 
\end{enumerate}

\begin{acknowledgments}
We thank the anonymous reviewer for the constructive feedback. We are grateful to Pauline Arriaga for sharing data that made this work possible. 
We thank Christine Chen, Catherine Espaillat, Chris Stark, Nick Ballering, and Yinuo Han for fruitful discussions. Z.D.L. acknowledges
support from U.S. National Science Foundation Astronomy and Astrophysics Research grants \#2307612. 
\end{acknowledgments}

\begin{contribution}

ZDL performed the analysis and was responsible for writing and submitting the manuscript. 
AJW and GV came up with the initial research concept and obtained the funding.
JKK was responsible for the spectrum data and phase functions of MagAO-X. 
All authors contributed to the manuscript. 


\end{contribution}

%
\facilities{MagAO-X}

\software{Matplotlib \citep{Hunter:2007}, numpy \citep{harris2020array},
          }


\appendix

\section{Additional Validation of \texttt{glitterin}} \label{sec:more_glitterin_test}

Since the work here shows that \texttt{glitterin} infers a large $k$ with a fairly large $\renc$, we conducted an additional Discrete Dipole Approximation simulation with \texttt{ADDA} \citep{Yurkin2011} to check the predictions of the neural network following the original procedure described by \cite{Lin2025PASP..137l4502L}. We adopt $m=3+3i$ and the largest $\xenc$ achievable was $\xenc=50$, which is larger than the $\xenc=35$ of the original training set at $m=3+3i$. For $\xenc=50$, each irregularly shaped grain took on average 40.5~hours, or $\sim 2.3$ years for 500 samples in total.\footnote{The new simulation results are available at \url{https://doi.org/10.7910/DVN/CWLYZL}.} 

Following the definitions related to Eq.~\ref{eq:radiation_transfer}, the albedo is defined as 
\begin{align}
    \omega \equiv \frac{\Csca}{\Cext}
\end{align}
while we also define $\varepsilon \equiv 1 - \omega$ for convenience. 
The extinction, absorption, and scattering efficiencies are defined as the respective cross-section normalized by a characteristic area through
\begin{align} \label{eq:C=Q_pi_r^2}
    C_{i} \equiv Q_{i}^{j} \pi r_{j}^{2}
\end{align}
where $i$ can be `ext', `abs', or `sca', which stands for extinction, absorption, and scattering, respectively, and $j$ can be `vol', `pja', or `enc', which corresponds to normalization based on $\rvol$, $\rpja$, or $\renc$, respectively. We denote $N_{12} \equiv - Z_{12} / Z_{11}$, but $N_{ij} \equiv Z_{ij} / Z_{11}$ for the $Z_{22}$, $Z_{33}$, $Z_{34}$, and $Z_{44}$ elements. 

\begin{figure*}
    \centering
    \includegraphics[width=\textwidth]{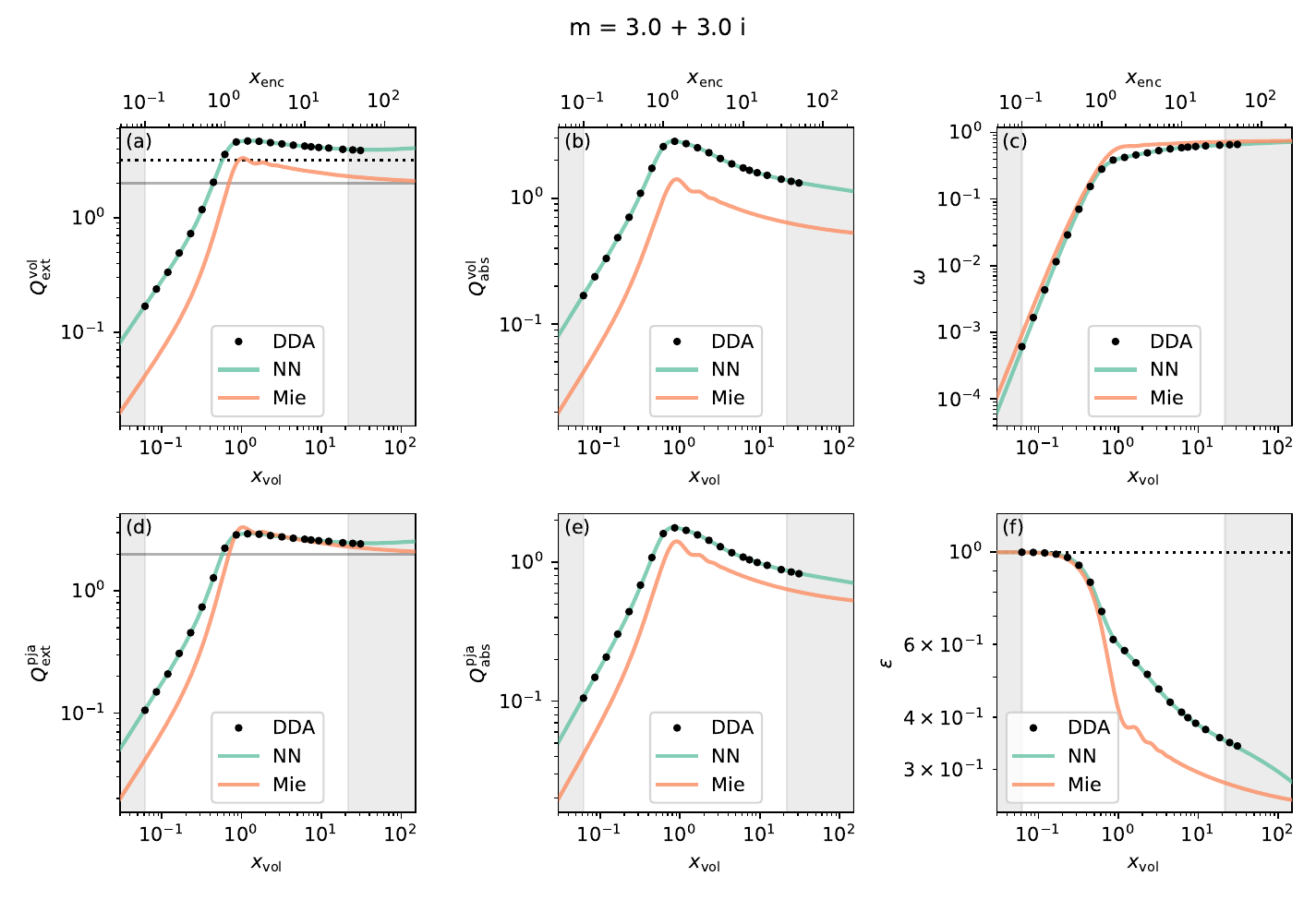}
    \caption{
        Extinction and absorption efficiencies along with albedo as a function of $\xvol$ for irregularly shaped grains and spherical grains with the same volume. The refractive index here is $m=3+3i$. 
        Panels (a) and (d): the exinction efficiencies $Q_{\text{ext}}^{\text{vol}}$ and $Q_{\text{ext}}^{\text{pja}}$ (Eq.~\ref{eq:C=Q_pi_r^2}). The values for spheres are the same in both panels. In panel (a), the horizontal grey solid line marks the value in the geometrical limit, $Q_{\text{vol}}^{\text{pja}}=2$, for spheres, while the horizontal dotted line is the geometrical limit for the Agglomerated Debris Particles. In panel (b), both shapes have the same $Q_{\text{vol}}^{\text{pja}}=2$.
        Panels (b) and (e): the absorption efficiencies $Q_{\text{abs}}^{\text{vol}}$ and $Q_{\text{abs}}^{\text{pja}}$.
        Panels (c) and (f): $\omega$ and $\varepsilon$. For each panel, the green solid lines are predictions from the neural network. The black circles are independent DDA calculations that the neural network did not use for training. The data point of the largest grain we could simulate has $\xenc=50$ (or $\xvol=30.9$). 
        The orange lines are calculations from Lorenz–Mie theory. The top axes show $\xenc$ for the irregularly shaped grains. The left and right regions are shaded to show the minimum and maximum $\xenc$ of the training data for $\texttt{glitterin}$ at $m=3+3i$.
        This plot follows Figure 4 of \cite{Lin2025PASP..137l4502L}. 
    }
    \label{fig:plot_x_3.0_3.0i_loglog.pdf}
\end{figure*}

Fig.~\ref{fig:plot_x_3.0_3.0i_loglog.pdf} shows several cross-sections and their dependence on $\xvol$ for the new set of \texttt{ADDA} simulations. We compare the results against calculations from \texttt{glitterin}. Furthermore, we compare the results when assuming a sphere of the same $m$ and $\xvol$ using the Lorenz-Mie theory code from \texttt{dsharp\_opac} \citep{Birnstiel2018ApJ...869L..45B}. 
At the largest $\xenc$, the relative error of $\Cext$ is $1.44\%$ and the absolute error of $\varepsilon$ is $0.2\%$.

\begin{figure*}
    \centering
    \includegraphics[width=\textwidth]{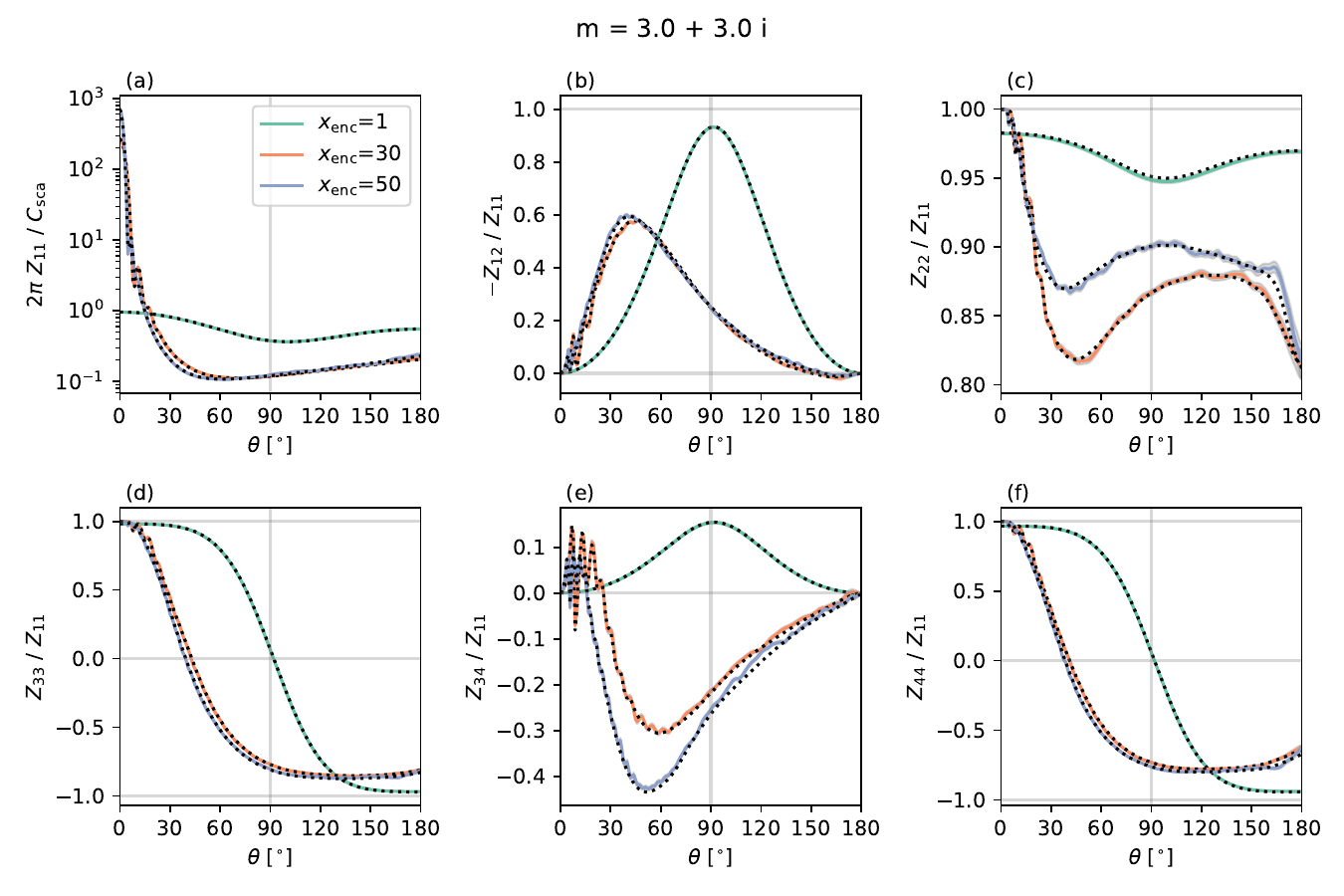}
    \caption{
        Comparing \texttt{glitterin} against an independently calculated visualization set with $m=3+3i$.
        Each panel shows one of the scattering-matrix elements for $\xenc=1$, 30, and 50 in green, orange, and blue solid lines, respectively. The filled gray region corresponds to the $1\sigma$ error in the population average. The dotted black lines denoting the \texttt{glitterin} output for each $\xenc$ are not colored for easier interpretation, since the model values are all close to the independent calculations. 
        The horizontal lines in panels (b), (c), (d), (e), and (f) denote $N_{ij}=-1$, 0, or 1. The vertical gray lines denote $\theta=90^{\circ}$. 
        This plot follows Figure 8 of \cite{Lin2025PASP..137l4502L}. 
    }
    \label{fig:zij_x_3.0_3.00i}
\end{figure*}

Fig.~\ref{fig:zij_x_3.0_3.00i} compares the angular profiles of the independent calculation and $\texttt{glitterin}$ at various $\xenc$. 
The average relative error for $2 \pi Z_{11} / \Csca$ is $2.3\%$, while the average absolute error for $N_{12}$, $N_{22}$, $N_{33}$, $N_{34}$, and $N_{44}$ are $0.48\%$, $0.27\%$, $0.70\%$, $0.81\%$, and $0.70\%$, respectively. Like the visualization sets explored by \cite{Lin2025PASP..137l4502L}, \texttt{glitterin} demonstrates remarkable accuracy even at $\xenc$ beyond the original training set. 

From Sec.~\ref{sec:application}, the inferred minimum grain has $\xenc \sim 9.1$~$\mu$m, which corresponds to $\xenc \sim 75$ at $i'$-band ($\lambda=762$~nm). Unfortunately, it is too prohibitive to reach that $\xenc$ with proper DDA for the $n$ and $k$ of interest. 
The comparison here demonstrates that $\texttt{glitterin}$ is likely capable of generalizing the true DDA simulations of relative large $\xenc$ even in the $n \sim 3$ and $k\sim 3$ regime. 

\section{Sampling the Scattering Angle at Uniform Spatial Resolution} \label{sec:sampling_method}
In Sec.~\ref{sec:application}, we aimed to fit the scattering profiles as a function of scattering angle $\theta$ that were modeled in previous works \citep{Arriaga2020AJ....160...79A, Kueny2026ApJ..1001..189K}. To properly assess the comparison between data and model requires knowing the independent measurements constrained by the finite spatial resolution. Since the disk is inclined, a uniform spatial resolution does not translate to a uniform $\theta$. Here we formulate the sampling in $\theta$. 

We assume a vertically thin and narrow ring of radius $R$ and use $\Phi$ to describe the azimuthal angle in the disk midplane. Let $(x,y)$ be the image coordinates and let the ring be inclined such that the far side of the ring is along $+x$ and the $y$-axis is along the ring major axis. The ring will have coordinates
\begin{align} \label{eq:xy_from_RPhi}
    x &= R \cos \Phi \cos i \nonumber \\
    y &= R \sin \Phi
\end{align}
where $i$ is the inclination with $i=0$, meaning a face-on view. The stellar photons originating from the disk center travel radially and scatter once before reach the observer. It is straightforward to find that the scattering angle $\theta$ is related to $i$ and $\Phi$ by
\begin{align} \label{eq:cos_theta_from_i_Phi}
    \cos \theta = - \sin i \cos \Phi \text{ .}
\end{align}
For $i=0$ (face-on view), all photons scatter by $\theta=90^{\circ}$ (side-scattering) regardless of $\Phi$. For $\Phi=0$ (along the $+x$ axis), we have $\cos \theta = -\sin i < 0$, which is in the backscattering half following our definition. 

A finite spatial resolution is related to 
\begin{align}
    dx &= - R \sin \Phi \cos i d \Phi \\
    dy &= R \cos \Phi d \Phi \nonumber
\end{align}
from which we can define the distance through
\begin{align} \label{eq:ds_for_an_arc}
    ds \equiv \sqrt{dx^{2} + dy^{2}} = R d \Phi \sqrt{1 - \sin^{2} i \sin^{2} \Phi} \text{ .}
\end{align}
The distance is controlled by a change in $\Phi$ and we thus define 
\begin{align}
    S(\Phi) \equiv \int d s = R \int_{0}^{\Phi} \sqrt{1 - \sin^{2} i \sin^{2} \phi} d \phi,
\end{align}
where $\phi$ here is a dummy variable. The integral is the elliptic integral of the second kind in the form of $E(\Phi,\sin^{2} i)$ and is readily implemented in \texttt{scipy}. We first assess $\Phi=90^{\circ}$, which is along the major axis, since it is the furthest point from the center and is least susceptible to the inner working angle. For the $j$th point, we solve for $\Phi_{j}$ such that
\begin{align}
    S(\Phi_{j}) = S(90^{\circ}) + j \times \sigma
\end{align}
where $\sigma$ is the spatial resolution. Once $\Phi_{j}$ are determined, one can obtain the corresponding scattering angle $\theta_{j}$ through Eq.~\ref{eq:cos_theta_from_i_Phi}, noting that $\theta$ can only range from $0$ to $\pi$. 


\section{Semi-analytical solutions to the scattered light and thermal emission} \label{sec:semianalytical_solutions_scattering_thermal}

Debris disks are often assumed to be optically thin, which simplifies radiation transfer enormously. To aid our understanding of the flux density across the spectrum, we develop an illustrative semi-analytical model, which allows reproduceability, eases the cost of fitting data across wavelengths, and allows comparisons to numerical simulations for future works. We continue the cylindrical coordinate system and notation as in Sec.~\ref{sec:sampling_method}.

There are two assumptions for the scattered flux. First, the disk is optically thin. In this limit, we can ignore extinction and also ignore multiple scattering. Second, we assume the disk is geometrically thin in the vertical direction such that we can sufficiently ignore variations along the line of sight. For HR~4796A, the disk scale height $H$ is very small, at approximately $1\%$ of its radius $R$ based on scattered light images and also the resolved millimeter image \citep{Chen2020ApJ...898...55C, Kueny2026ApJ..1001..189K, Zawadzki2026A&A...705A.197Z}. For a disk inclination of $i=76.5^{\circ}$, the viewer is at $\sim 13.5^{\circ}$ away from the disk midplane, whereas the disk scale height is a mere $\sim 0.6^{\circ}$ away from the disk midplane. Thus, the disk is flat as far as the observer is concerned. 

There are also two assumptions for the thermal emission. Again, we assume the disk is optically thin, in which case, the total emission does not depend on the disk orientation. Second, we assume the disk is isothermal. Generally, the temperature of the disk irradiated by a central star is expected to vary with disk radius by $T \propto R^{-0.5}$. For HR~4796A, the disk ring appears extremely narrow. The ring width is $\sim 8\%$ of the ring radius \citep{Arriaga2020AJ....160...79A, Kueny2026ApJ..1001..189K, Han2026A&A...705A.196H}, which means a fractional difference in temperature of $\sim 4\%$. 

\subsection{Blocked, uniform density ring of a single grain size}
We first illustrate the derivation with an extremely simple disk structure. Assume the disk only has a single-grain-size population and is homogeneous with number density $N_{d}$ from a minimum disk radius $R_{\text{min}}$ to a maximum disk radius $R_{\text{max}}$ and within a scale height $H$. Assume the star emits as a blackbody with temperature $T_{*}$ and radius $R_{*}$ without any polarization. 
Considering the radiation transfer equation in the optically thin limit with only scattering, then the Stokes~$I$ of Eq.~\ref{eq:radiation_transfer} becomes 
\begin{align}
    \frac{d I_{\nu}^{(s)}}{d s} = N_{d} Z_{11}(\theta) \pi \bigg( \frac{R_{*}}{R} \bigg)^{2} B_{\nu}(T_{*})
\end{align}
where we have assumed the star appears as a point source to the grains, so that the scattering angle $\theta$ is determined just from Eq.~\ref{eq:cos_theta_from_i_Phi}. For an inclined line of sight to the observer, the pathlength is $ds = dz / \cos i$ for the vertically thin disk. The emergent Stokes~$I$ from a local patch of the disk is thus
\begin{align} \label{eq:Inu_single_scattering}
    I_{\nu}^{(s)} = \frac{1}{\cos i} \int N_{d} d z Z_{11}(\theta) \times \pi \bigg( \frac{R_{*}}{R} \bigg)^{2} B_{\nu}(T_{*}).
\end{align}
Note that we assumed that $\theta$ does not depend on $z$ because the disk is vertically thin. The column density is $\int_{-H}^{H} N_{d} dz = 2 H N_{d}$ for the constant density case. 
The flux density $F_{\nu}$ from the disk is simply the integration of the intensity of the disk over the solid angle. Since the disk is at a distance $D$ away from the observer, the flux density is simply $\iint I_{\nu} dx dy /D^{2}$ where $x$ and $y$ are the image coordinates. For an inclined flat disk, the midplane Cartesian coordinates, $X$ and $Y$, are related to $x$ and $y$ through a $\cos i$. One can deduce that
\begin{align} \label{eq:Fnu_definition}
    F_{\nu} = \frac{1}{D^{2}} \cos i \iint I_{\nu} dX dY = \frac{1}{D^{2}} \cos i \iint I_{\nu} R d \Phi dR
\end{align}
using Eq.~\ref{eq:xy_from_RPhi}, which is true for both scattering and thermal emission. The right-hand side is a change in the integration, which is applicable because the disk is vertically thin, and more convenient because the disk is axisymmetric. One can now incorporate Eq.~\ref{eq:Inu_single_scattering} into Eq.~\ref{eq:Fnu_definition} and arrive at 
\begin{align} \label{eq:Fnu_block_singlesize}
    F_{\nu}^{(s)} = F_{\nu}^{*} \times 2 H \ln \bigg( \frac{R_{\text{max}}}{R_{\text{min}}} \bigg) N_{d} \times \int Z_{11}(\theta) d \Phi
\end{align}
where the first factor, $F_{\nu}^{*}$, is the stellar flux density to the observer (Eq.~\ref{eq:stellar_flux_density}). 
This is why $F_{\nu}^{(s)} / F_{\nu}^{*}$ completely removes the effect of the star and contains all the properties of the dust and disk structure \citep{Augereau2006A&A...455..987A}. The second factor corresponds to the structure of the disk and the third factor corresponds to the detailed scattering properties of the dust at different viewing angles around the disk azimuth.

The disk-integrated flux density considering only thermal emission is simple. The emission of a particle is isotropic given through $dI_{\nu}^{(t)} / ds = N_{d} \Cabs$. Since the disk is isothermal, the flux only depends on the total number of particles: 
\begin{align}
    F_{\nu}^{(t)} = \frac{1}{D^{2}} \times \pi (R_{\text{max}}^{2} - R_{\text{min}}^{2}) \times 2 H \times N_{d} \Cabs B_{\nu}(T)
\end{align}
where $T$ is the disk temperature. It is well known and easily seen here that for both scattered light and thermal emission, without resolving the disk, $N_{d}$ is easily degenerate with its structure and exacerabated by unknowns in the composition. Resolving a disk is a necessary step towards breaking the degeneracy, made possible with improving adaptive optics \citep{Kueny2026ApJ..1001..189K} and high angular resolution images through radio interferometry \citep{Marino2026A&A...705A.195M}. Nevertheless, the gradient in the flux density spectrum is controlled solely by the temperature and the properties of the dust. 

\subsection{Double power-law disk and a size distribution}

We present the solution to a disk whose radial-density dependence is characterized by a double power-law (Eq.~\ref{eq:P_double_powerlaw}). We also assume a size distribution for the dust. The flux density of scattered light in this case is 
\begin{align}
    F_{\nu}^{(s)} = F_{\nu}^{*}
    \times \sqrt{2 \pi} n_{c} \int_{0}^{\infty} P(R/R_{c}) \frac{H}{R} d R
    \times \int_{\rmin}^{\rmax} \int Z_{11}(\theta) d \Phi \bigg( \frac{r}{r_{c}} \bigg)^{-3.5} d r,
\end{align}
which shares the same structure as Eq.~\ref{eq:Fnu_block_singlesize}. The second factor is now an integral over the radius, taking into account the radial dependence, and is generally true for any $P$. The third factor now requires an integration over the size distribution. 
We further simplify the second factor by noting that $h \equiv H/R$ is assumed to be fixed. Adopting $\hat{R} \equiv R / R_{c}$, we see that
\begin{align}
    \int_{0}^{\infty} P(R/R_{c}) \frac{H}{R} d R = h R_{c} \int_{0}^{\infty} P(\hat{R}) d \hat{R},
\end{align}
where the integral here is a dimensionless factor that can be integrated numerically. Note that $h R_{c}$ represents the height at $R_{c}$, i.e. the characteristic height. 

The flux density from thermal emission is also straightforward:
\begin{align}
    F_{\nu}^{(t)} = \frac{1}{D^{2}} 
    (2\pi)^{\frac{3}{2}} n_{c} 
        \times \int_{0}^{\infty} P(R/R_{c}) H R dR
        \times \int_{\rmin}^{\rmax} \bigg( \frac{r}{r_{c}} \bigg)^{-3.5} \Cabs dr 
        \times B_{\nu}(T).
\end{align}
Again, noting that $h$ is fixed and adopting $\hat{R}$, we have 
\begin{align}
    \int_{0}^{\infty} P(R/R_{c}) H R dR = h R_{c}^{3} \int_{0}^{\infty} P(\hat{R}) \hat{R}^{2} d \hat{R},
\end{align}
where the integral in the right-hand side is another dimensionless factor that can be integrated numerically. The prefactor $h R_{c}^{3}$ represents a characteristic volume. 


\bibliography{main}{}
\bibliographystyle{aasjournalv7}



\end{document}